# Numerical benchmarking of the sloshing regimes found in a horizontal cylindrical tank under lateral excitation

Pavan Kumar Kirar[a], Gioele Ruffini[b,*], Ignacio Sánchez-Ojeda[c], Maxwell Bischof[e], Mohamad Amin Ghazi[c], Leo Gonzalez[c], Cristian Flores[c], Adrian Krieger[d], Omar Ahmed Mahfoze[f], Wendi Liu[f], Arnaud G. Malan[e], Jacob Maarek[a], Edoardo Cipriano[a], Stéphane Zaleski[a,g]

[a] *Sorbonne Université and CNRS, UMR 7190, Institut Jean le Rond ∂'Alembert, F75005 Paris, France*
[b] *Institute of Marine Engineering (INM), National Research Council (CNR), Rome, Italy*
[c] *Universidad Politécnica de Madrid, Madrid, Spain*
[d] *Institute of Space Systems, German Aerospace Center (DLR), 28359 Bremen, Germany*
[e] *InCFD Research Group, Dept. of Mechanical Engineering, University of Cape Town, Cape Town, South Africa*
[f] *Daresbury Laboratory, Science and Technology Facilities Council (STFC), United Kingdom*
[g] *Institut Universitaire de France, UMR 7190, Institut Jean le Rond ∂'Alembert, F75005 Paris, France*

## ARTICLE INFO

## ABSTRACT

The increased interest in the transport of clean fuels, such as liquid hydrogen, is bringing into focus tank storage and slosh in cylindrical tanks. In this article we benchmark the performance of different computational fluid dynamics approaches to model an experimental campaign involving the excitation of a horizontal cylindrical tank. The experiment was previously carried out at the *Universidad Politécnica de Madrid* and involved a tank partially filled with water at different volumetric fill levels and excited at a range of frequencies which included the first two natural slosh modes. We model the resulting slosh using four finite-volume Volume-of-Fluid (VOF) and two Smoothed Particle Hydrodynamics (SPH) formulations as provided by the participating institutions. Benchmarking involved comparing predicted and measured lateral force and its frequency spectrum, the maximum free-surface elevation, the horizontal displacement of the liquid centre of mass, and selected free-surface snapshots. The results show that the lateral force is reproduced with good agreement for frequencies away from the natural frequencies. Cases close to the first and second natural frequencies are more demanding: the force signals exhibit violent sloshing features and larger numerical dispersion. The free-surface elevation, being a more sensitive local quantity than the integral force, presents larger dispersion of results, while the centre-of-mass displacement shows closer agreement among the numerical predictions. Snapshot comparisons confirm good agreement for compact free surfaces and reveal that, during impact and splashing events, the numerical interfaces tend to remain more intact than in the experiments.

## 1. Introduction

The increasing demand for a clean and environmentally friendly transportation industry requires the storage and transport of large amounts of liquid fuels at cryogenic temperatures, which entails several technological challenges that demand highly focused research. A typical example is the use of cryogenic hydrogen as a fuel in the civil aviation industry, which represents one of the key technological challenges that society currently faces. One of the fundamental components of the innovative developments that are taking place in the transport industry is the fuel tank. Challenges such as the design and optimization of cryogenic hydrogen storage in the aircraft industry are currently among the most advanced topics in applied fluid mechanics. The effects of the movement of large fluid masses on the stability of their containers or the overall vehicle are well-known even for missile

* Corresponding author.

*E-mail addresses:* pavan-kumar.kirar@sorbonne-universite.fr (P.K. Kirar), gioele.ruffini@cnr.it (G. Ruffini), i.sanchezo@upm.es (I. Sánchez-Ojeda), BSCMAX001@myuct.ac.za (M. Bischof), ma.ghazi@upm.es (M.A. Ghazi), leo.gonzalez@upm.es (L. Gonzalez), cristian.flores@upm.es (C. Flores), adrian.krieger@dlr.de (A. Krieger), omar-ahmed.mahfoze@stfc.ac.uk (O.A. Mahfoze), wendi.liu@stfc.ac.uk (W. Liu), arnaud.malan@uct.ac.za (A.G. Malan), jacob.maarek@sorbonne-universite.fr (J. Maarek), edoardo.cipriano@sorbonne-universite.fr (E. Cipriano), stephane.zaleski@sorbonne-universite.fr (S. Zaleski).

operations [1]. Understanding the thermo-fluid-dynamic phenomena occurring inside a cryogenic tank is a primary objective in transport engineering. Unlike other fields, the dynamic behaviour of aircraft induces complex sloshing phenomena and heat and mass transfer processes between the different phases of hydrogen and/or the tank walls. This understanding requires experimental evidence of the phenomena occurring inside the tank, which is normally obtained using scaled versions of full-scale tanks.

One of the primary objectives of this research is to understand how the liquid phase of a cryogenic fluid exchanges heat with its surroundings, which consist of the tank walls and the upper gaseous phase, both generally at slightly higher temperatures. Similar cases are found in the hydrogen transport industry [2]. For this type of thermo-fluid-dynamic study, it is generally assumed [3] that the problem is moderately decoupled with respect to its fluid-dynamic and thermal components. Although the fluid motion, particularly the free surface structure, governs the thermal evolution of the fluid and its heat and mass exchange, these thermal phenomena have little influence on the evolution of the free surface. This is equivalent to assuming that the thermal evolution of the multiphase fluid depends on the dominant sloshing regime, but not the other way around. This assumption allows the sloshing regimes to be studied independently of subsequent thermo-fluid-dynamic analyses, for which prior classification of the sloshing regimes is highly advantageous. According to [4], understanding wave kinematics is crucial for analysing the thermodynamic effects of sloshing, which can lead to pressure drops in non-isothermal cryogenic fuel tanks. Therefore, this work aims to carry out a comprehensive study over a range of amplitudes and frequencies typically employed in experimental studies at the scale of cryogenic transport tanks.

Thanks to the exhaustive experimental campaign conducted by Martín [5,6] at UPM to quantify the impact of liquid load and its effect on the stability of trucks, we have an unpublished database that deserves thorough analysis. Although the research focused on liquid transportation in trucks, most of its findings remain applicable to the current context of several transport industries. A large number of sloshing scenarios typically found in liquid transport industries were analysed.

Extensive studies on tank sloshing since the 1960s have been conducted across various domains, such as aerospace, maritime, and road transport, with a comprehensive summary provided by [7]. In the sloshing flows analysed, it is important to distinguish between frequencies far from resonance, where some linear approximations may remain valid, and frequencies close to resonance, where nonlinear effects – such as the formation of hydraulic jumps at low fill levels – become more significant. The challenge of simulating fluid sloshing behaviour has been addressed through various degrees of approximation from a numerical/theoretical perspective. Theoretically, linear wave theories assume potential flows, inviscid fluids, and linear kinematic conditions at the free surface. These theories agree well with experimental data, but only for small motion amplitudes, as noted by [8]. This has led to the use of numerical solutions of the Navier–Stokes equations, along with continuity and free-surface conditions, as a better approximation.

In this work, we focus on the horizontal cylindrical tank of length $L$ and diameter/radius $D = 2R$, as it appears to be the configuration most commonly used in innovative projects within the cryogenic transportation industry [9], where the frequency values for the first antisymmetric sloshing mode have been established for circular sections by Budiansky et al. [10] and confirmed experimentally by [1]. In [11], the authors experimentally investigated isothermal sloshing in a small-scale horizontal cylindrical tank with $L/D = 1.5$ subjected to vertical sinusoidal excitation.

The numerical study of sloshing has evolved from simplified analytical models to highly sophisticated computational fluid dynamics (CFD) frameworks, which discretize the Navier–Stokes equations, using either finite volume or SPH. With the advent of increased computing power, mesh-based Eulerian numerical methods have become the industry standard. These are complemented by the Volume of Fluid (VOF) method, the most popular approach for capturing the interface between liquid and gas. While it is robust and mass-conservative, it requires very fine meshes near the walls to resolve the boundary layer and avoid numerical diffusion at the interface. Lagrangian, meshless, and particle-based methods represent the latest frontier in sloshing research, excelling at handling extreme topological changes in the fluid, such as splashing and wave breaking. In particular, the Smoothed Particle Hydrodynamics (SPH) method is inherently capable of simulating violent sloshing without the need for a predefined mesh.

Research regarding numerical simulations in isothermal sloshing problems has been extensive and diverse, covering both mesh-based and meshless methods. To be more specific, we will restrict this introduction to authors who have worked with horizontal cylindrical isothermal tanks with an aspect ratio of $L/D > 1$. In [12,13], OpenFOAM is applied to a 3D scaled horizontal cylinder with rounded caps and pitch rotation similar to those used in the liquefied natural gas (LNG) industry. Different sloshing regimes, from little free surface deformations to severe sloshing conditions with violent jets, are studied for the scaled version of the rotating tank. In [14], the sloshing characteristics in a small cylindrical tank with 2:1 semi-elliptic heads undergoing a harmonic pitch motion with different fill levels and frequencies, but with constant amplitude is studied. Results from two- and three-dimensional OpenFOAM numerical simulations are compared with laboratory experiments. Liu and Lin [15] used a Smagorinsky–LES approach to study 3D nonlinear liquid sloshing with broken free surfaces integrating the spatially averaged Navier–Stokes equations implemented in the code NEWTANK. The numerical model is validated against the experimental data for 2D and 3D liquid sloshing with different viscosities.

More recently and based on the “CCP-WSI Blind Test Series 5: Isothermal Sloshing in a Circular Tank”, [16,17] performed different CFD approaches for simulating the breaking waves and wave-structure interactions of the quasi-2D horizontally oriented circular tank manufactured by Colville [18] under forced harmonic horizontal and vertical excitation. For the numerical simulations [17] used the OpenFOAM software and [16] used a mesh-free incompressible Smoothed Particle Hydrodynamics (ISPH) method.

This paper is organized as follows: Section 2 describes the theoretical framework of the problem; Section 3 details the experimental setup, the parameter space, and the experimental methodology; Section 4 will describe the different numerical approaches used and Section 5 presents and compares the results obtained by the different participants. Finally, we will present the conclusions in Section 6.

## 2. Description of the problem

The primary objective of this study is to evaluate the ability of various numerical approaches to provide accurate approximations of experimental data obtained for different sloshing regimes within a horizontally oriented, partially filled circular cylinder. As shown in Fig. 1 the coordinate system is centred on the cylinder base closest to the camera with the $Y$-axis in the direction of motion and the $Z$-axis in the direction opposite to gravity. In this setup, the tank of volume $V$ contains a liquid volume $V_L$ (coloured water, see Fig. 1), while the remaining space is filled with air. The fill level FL is defined as the volumetric ratio of the liquid to the total cylinder volume: $\mathrm{FL}(\%) = 100V_L/V$. Given the significant density difference between the liquid and the air, the inertia of the ullage phase is considered negligible.

Apart from the initial transients, the tank is subjected to a harmonic sway excitation

$$y = A \sin(\omega t), \tag{1}$$

where $y$ is the horizontal sway coordinate, $A$ is the amplitude, $\omega = 2\pi f$ is the sloshing angular frequency, $f$ is the time frequency and $t$ is time. Summing up, the degrees of freedom of the experiment are:

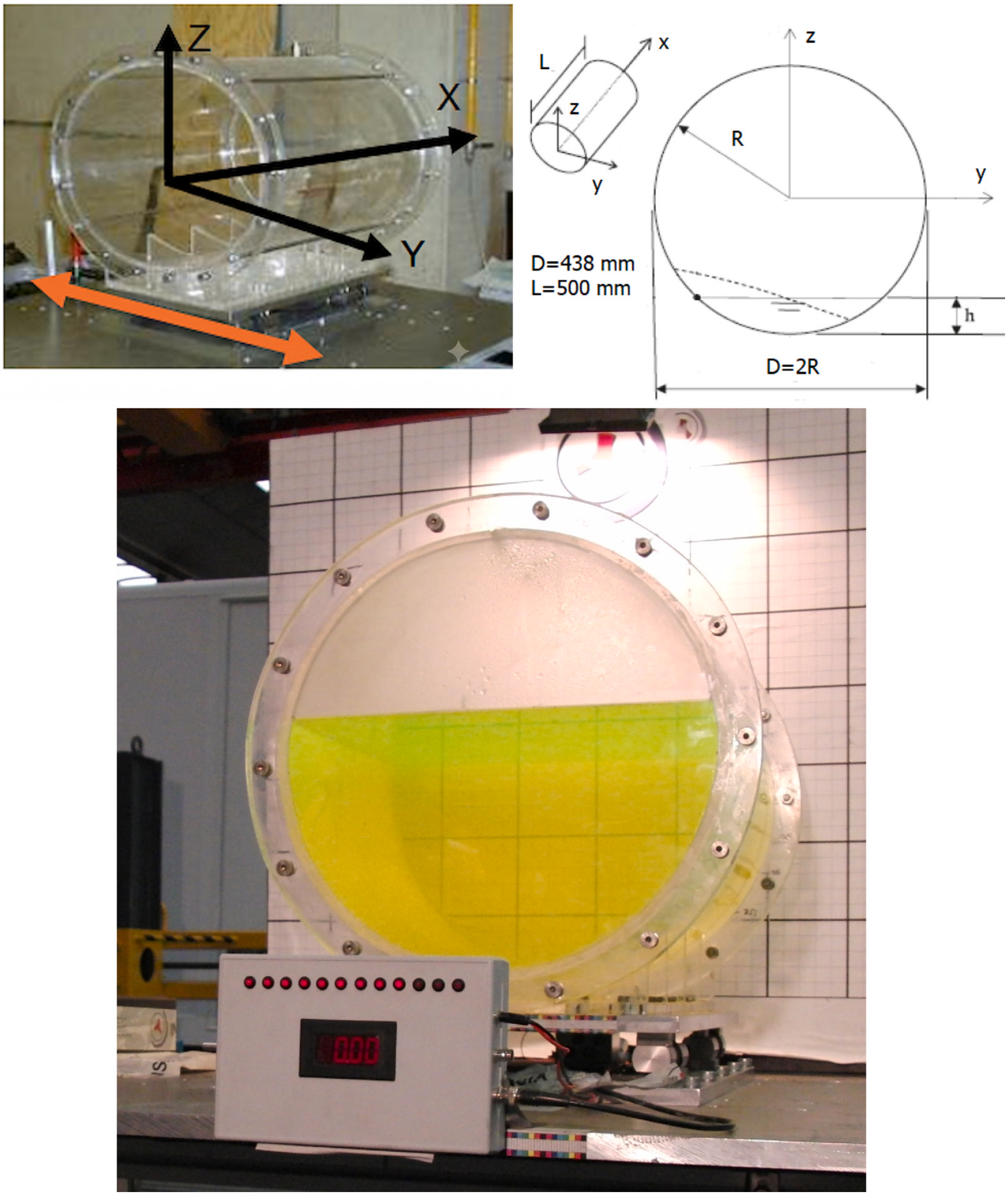

**Fig. 1.** Top left: Empty tank studied and its coordinate system, where the orange line denotes oscillatory movement of the platform. Top right: Schematic representation of the tank geometry and dimensions. Bottom: Photograph of the experimental setup showing the partially filled tank.

- Excitation amplitude $A$,
- Excitation frequency $f$,
- Fill level FL.

The dimensional analysis of the problem has been previously conducted, enabling the estimation of dimensionless groups derived from the governing equations [19–21]. These studies conclude that the problem is primarily governed by the geometric aspect ratio $L/D$, the fill level FL, and the Froude number defined as $Fr = A\omega/\sqrt{gD}$, where $g$ is gravity. Depending on the fluid properties and tank kinematics, the Reynolds ($Re$) and Weber ($We$) numbers may also exert influence. The use of these dimensionless parameters is crucial, as it enables the comparison of experimental setups across varying tank scales and fluid properties, thereby facilitating the optimization of dynamic similarity.

The forces arising from fluid sloshing dynamics are primarily governed by the pressure distribution on the tank wall. In a rigid container, the hydrodynamic pressure of the contained liquid is generally composed of two distinct components:

- One component is directly proportional to the tank's acceleration and is caused by the part of the fluid that moves in unison with the tank.
- The other component, known as "convective pressure", is due the sloshing motion of the free surface. This component can be simulated using a series of mechanical analogies, such as mass–spring systems or a mass suspended from a pendulum [22].

During sinusoidal excitation, the temporal evolution of the force $F_y$ is primarily sinusoidal. It however often exhibits additional harmonics depending on the proximity of the excitation frequency to the natural sloshing frequencies of the liquid.

## 3. Experimental background

This subsection briefly describes the experimental campaign that serves as the basis for the PhD thesis by Ángel Martín [5,23] as shown in Fig. 1. The tank consists of a cylinder with flat end-caps, with a diameter $D = 438$ mm and a length $L = 500$ mm. This represents a 1:5 scale model of a tank typically found in industrial applications, which features a full-scale cross-sectional area of $3.7\ \mathrm{m}^2$. The cylinder walls are constructed from 10 mm thick methacrylate, ensuring optical access for flow visualization while maintaining high structural rigidity to minimize deformation during testing. The working fluid is water mixed with a fluorescent dye to enhance visualization and image acquisition. The complete experimental campaign – including the tested amplitudes, fill levels, and frequencies – is detailed in [23].

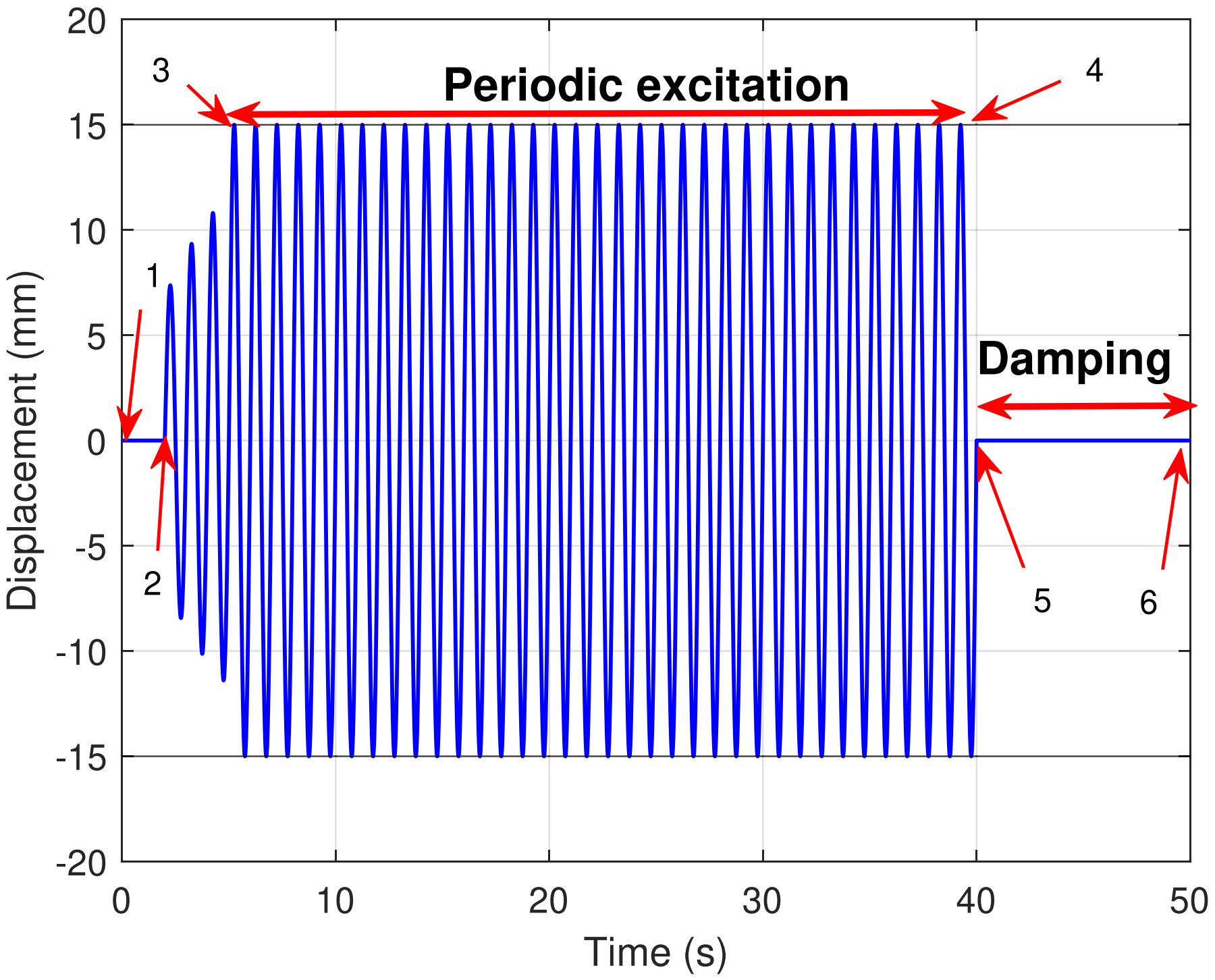

**Fig. 2.** Tank excitation and data acquisition process. The different regions of study are indicated as follows: (1) start of the data acquisition system; (2) commencement of tank excitation; (3) beginning of the periodic steady-state excitation; (4) end of the periodic excitation; (5) cessation of tank movement; and (6) termination of the data acquisition process.

During the experimental campaign, the dominant natural frequencies within the range $f \in [0.4, 2.6]$ Hz were measured [5] and validated using numerical models [23]. A strong agreement was observed, identifying two resonant frequencies, $f_1$ and $f_2$, which are dependent on the fill level and correspond to antisymmetric modes. These first and second antisymmetric modes are consistent with findings in the literature [24,25] and are expressed as frequency intervals according to the fill level: $f_1 \in [1.06, 1.55]$ Hz and $f_2 \in [2.29, 2.63]$ Hz. Following the notation proposed by [25], various free-surface oscillation modes arise depending on the longitudinal/transverse excitation: Antisymmetric–Antisymmetric (AA), Symmetric–Antisymmetric (SA), Antisymmetric–Symmetric (AS), and Symmetric–Symmetric (SS). In this study, since the excitation is restricted to the lateral $y$-direction, the system primarily excites 2D modes, specifically the SA (Symmetric–Antisymmetric) modes. Furthermore, as noted by [4], within this frequency range, symmetric (SS) modes are not triggered unless the tank is subjected to vertical excitation.

For each combination of the degrees of freedom of the problem (fill level, frequency and excitation amplitude) the lateral excitation process is represented in Fig. 2. During excitation the tank position and the lateral force are recorded and the free surface filmed. To eliminate noise in the force signal, a third-order low-pass Butterworth filter with a cut-off frequency of 25 Hz was applied to the measured signal.

### *3.1. Hydrodynamic forces*

The forces measured by the load cells of the sloshing rig include the hydrodynamic actions but also the inertial elements attached to the load cell and gravity components of the tank itself. The slosh tests are referred as *wet tests*. In order to obtain only the hydrodynamic forces for CFD comparison, which means the action of the liquid water on the tank walls, two different experiments have to be performed in order to separate the liquid action from the contribution of the solid elements. Consequently, additional tests referred as *dry tests* were carried out at the same frequencies and amplitudes with the empty tank. The hydrodynamic forces are then computed as follows:

$$\mathbf{F}_F^f = \mathbf{F}_{LC}^d - \mathbf{F}_{LC}^f. \tag{2}$$

Here $\mathbf{F}_{LC}^d$ and $\mathbf{F}_{LC}^f$ are respectively the measured dry and wet test forces. The derivation of this equation can be found in Appendix A. To ensure accurate calculation of the hydrodynamic force requires precise synchronization of the *wet* and *dry* test measurements. The procedure used to achieve this synchronization is also detailed in Appendix B.

## 4. Numerical methodologies

This section summarizes the numerical modelling approaches employed by each participant. To facilitate clarity throughout this work, each methodology is assigned a unique ID (see Table 1) for easy cross-referencing. Given the diversity of methods, information is presented in three tiers: first, a brief overview of each methodology is provided in the following subsections; second, these numerical details and computational resources are synthesized in Tables 1 and 2; and finally, readers are directed to the corresponding ‘Code Name/Ref.’ for further information regarding the underlying numerical schemes and software implementations. The fluid properties used in all simulations are listed in Table 5.

**Table 1**
Summary of the numerical model parameters. ID is the naming convention used for the participating groups. Code Name/Ref. is the popular name of the software with a reference to further information. Free Surface treatment (Free Surf.) is either, volume of fluid (VOF) or single phase flow (SP). Surface tension (ST) is included (yes) or neglected (no). For the time step ($\Delta t$), a condition dependent on the Courant number (C) is employed. Turbulence treatment is either RANS or LES, or else no turbulence treatment is considered necessary as one is close to a detailed numerical simulation (DNS). The number of cells/particles used for each case is also presented.

| ID | Code Name/Ref. | Dim. | Free Surf. | ST | $\Delta t$ | Turb. Model | # of Particles or Cells ($\times 10^3$) |
|---|---|---|---|---|---|---|---|
| UPM-FV | Star-CCM+ [26] | 3D | VOF | No | $C \leq 0.2$ | RANS $k-\epsilon$ | 1070 |
| UPM-SPH | AQUAGPUSPH [27] | 3D | SP | No | $C \leq 0.2$ | LES | 14–300 |
| UCT | AlphaFlow® [28] | 2D | VOF | No | $C \leq 0.2$ | LES | 52.5 |
| SU | Basilisk [29] | 2D | VOF | Yes | $C \leq 0.5$ | None (DNS) | 262[a] |
| UKRI | OpenFOAM [30][31] | 3D | VOF | Yes | $C \leq 0.25$ | RANS RNG-$k-\epsilon$ | 2040 |
| CNR | $\delta$-LES-SPH [32] | 2D | SP | Yes | $C \leq 0.6$ | LES | 126–377 |
| DLR | OpenFOAM [33][31] | 2D | VOF | Yes | $C \leq 0.15$ | RANS RNG-$k-\epsilon$ | 0.4 |

[a] At $t = 0$, AMR.

**Table 2**
Summary of the computational resources used by the different participating groups.

| ID | 2D/3D | # of Cores/GPUs | RAM (GB) | CPU hours (wall-clock time × # cores) |
|---|---|---|---|---|
| UPM-FV | 3D | 48 Cores | 120 | 974.4–2241.6 |
| UPM-SPH | 3D | 1 GPU | 40 | 8.0 –24.0 |
| UCT | 2D | 12 Cores | 96 | 8.4–172.8 |
| SU | 2D | 4–32 Cores | 126 | 8.1–1734.2 |
| UKRI | 3D | 128 Cores | 1.7 | 1280–2560 |
| CNR | 2D | 12 Cores | 0.8 | 330–1074 |
| DLR | 2D | 1 Core | 126 | 0.04–0.14 |

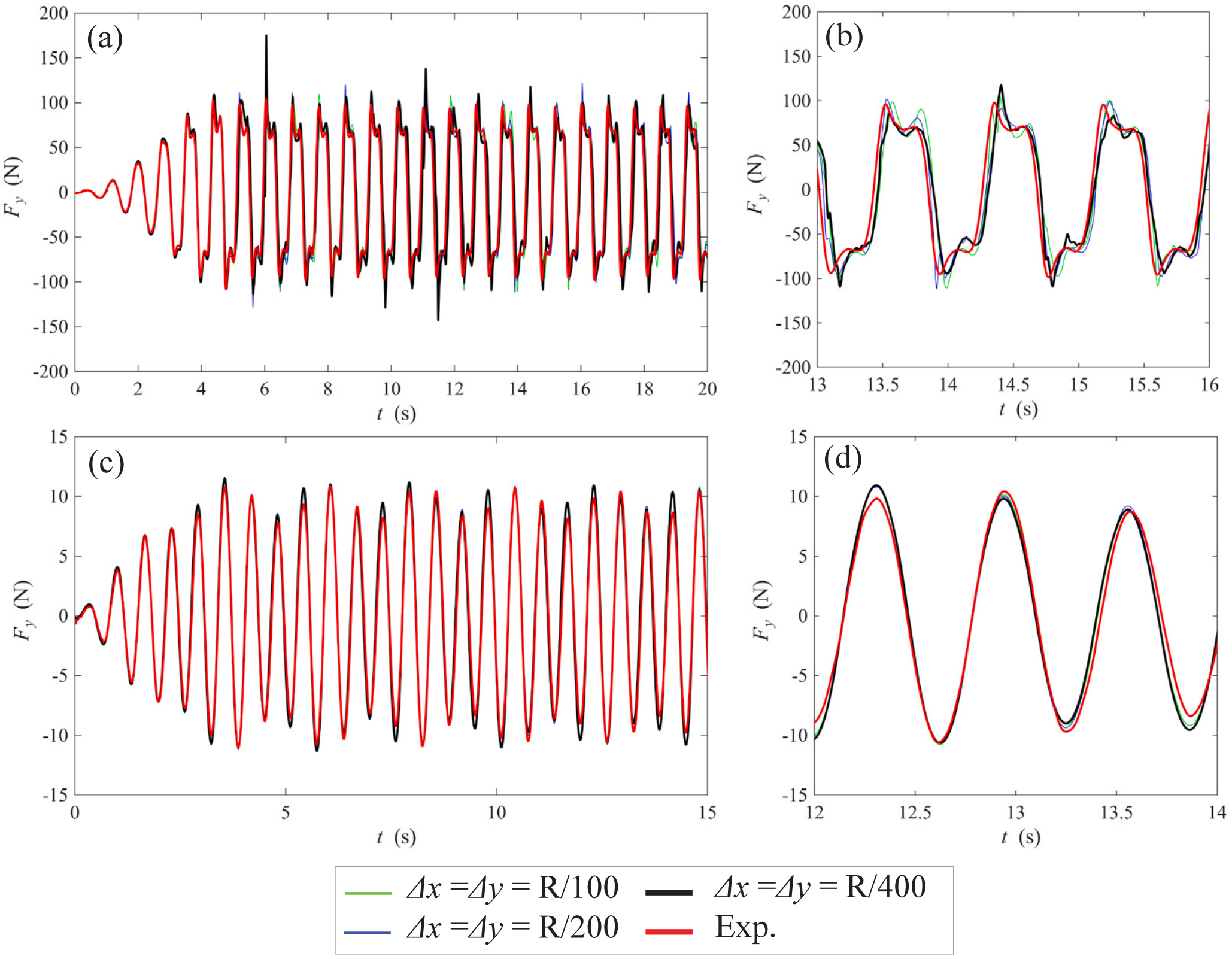

**Fig. 3.** Numerical results of the convergence analysis for (a, b) 50% fill $f = 1.2$ Hz (c, d) 25% fill $f = 1.6$ Hz when the $\delta$-LES-SPH code was used by the CNR.

### *4.1. CNR*

The model adopted belongs to the class of Smoothed Particle Hydrodynamics (SPH) models, which belong to the $\delta$-LES-SPH scheme described in Antuono et al. [32] in its quasi-Lagrangian form with some minor modifications that are briefly reported below. In this SPH framework, the fluid is assumed to be weakly compressible and barotropic. This implies that the fluid pressure field is tightly related to the evolution of the density field through a state equation. As in Antuono et al. [32], a linearized equation is used and a numerical sound speed $c_0$ is adopted. As discussed in [34,35], the kinematic and dynamic boundary conditions at the free surface are intrinsically satisfied within the present SPH method. Conversely, proper techniques have to be used in order to enforce boundary conditions along solid surfaces. In the present case, a no-slip boundary condition is enforced along the solid body surface with a clone particle technique, as described in [36]. This technique has already been applied to simulate violent sloshing phenomena in [37], proving to be robust and accurate. Simulations were carried out in a 2D domain, given the prevalent 2D characteristics of the flow [6] in the analysed tests, applying a non-inertial frame of reference. The time step was controlled through a Courant number defined as in [38]. Additionally, some force results were filtered following [39], ensuring that the relevant spectral response peaks would remain unaffected. A zero-phase fourth-order-equivalent Butterworth filter was used for the filtering process. In the following section, the convergence of the numerical results is summarized.

#### 4.1.1. Convergence

Fig. 3 shows the convergence of the numerical results for increasing resolutions when solving the 50% fill $f = 1.2$ Hz and 25% fill $f = 1.6$ Hz cases. These two cases were chosen due to the very different regimes, with a more violent one in Fig. 3(a, b) and one characterized by a compact flow in Fig. 3(c, d). All numerical cases chosen for the current study were carried out using three resolutions, namely $N = 100$, $N = 200$, and $N = 400$ where $N = \Delta x/R = \Delta y/R$ and $R$ is the tank radius. A normalised root-mean-square error (nRMSE) defined by Eq. (7) of 6% was measured for all three resolutions between all tests carried out, quantitatively quantifying convergence. All the results shown in the remainder of the text are shown only for the highest resolution (N = 400).

### 4.2. SU

Basilisk is an open-source CFD framework specifically conceived for interfacial flow simulations on adaptive quad/octree grids [29,40]. It discretizes the governing equations with the Finite Volume method and solves the incompressible Navier–Stokes equations through a second-order, time-staggered, collocated approximate-projection method. The gas–liquid interface is captured with a conservative, directional-split geometric Volume-Of-Fluid (VOF) scheme [41]. Curvature is obtained from height functions [40], and surface tension is applied through a well-balanced Continuous Surface Force formulation [40,42] which minimizes spurious currents. Gravity is introduced in a similar manner as an interfacial force [43]. Basilisk handles solid geometries of arbitrary shape using an embedded-boundary method [44], which Tavares et al. [45] recently coupled to the VOF advection scheme to impose contact angles accurately on generic solid boundaries.

In the present work, Basilisk is used to simulate isothermal sloshing in moving cylindrical tanks. To this end, the incompressible Navier–Stokes solver is extended to a moving reference frame, which accounts for the rigid-body motion of the tank imposed through the velocity boundary conditions.

We further observed that the model of Tavares et al. [45] is affected by numerical pinning, which non-physically hinders the motion of the contact line along the solid tank wall. This small-cell artefact is removed by extrapolating the interface into the solid boundary starting from one cell inside the fluid, rather than from the physical solid coordinate. The procedure effectively introduces an implicit slip length of the order of the cell size, allowing the contact line to slide along the solid boundary without any modification to the VOF advection scheme.

All the simulations reported here rely on adaptive mesh refinement to reduce the computational cost (see Fig. 4). Grid adaptation is driven by a wavelet-based error estimator [46], here applied to the velocity, the liquid volume fraction, and the solid boundaries. The maximum refinement level is set to 9, corresponding to a minimum cell size of 0.941 mm. The physical properties of the system (density, viscosity, and surface tension) are those of air and water at ambient conditions (see Table 5). The time step is controlled by the Courant–Friedrichs–Lewy (CFL) condition, set to 0.5 to ensure the stability of the explicit integration of the VOF advection step.

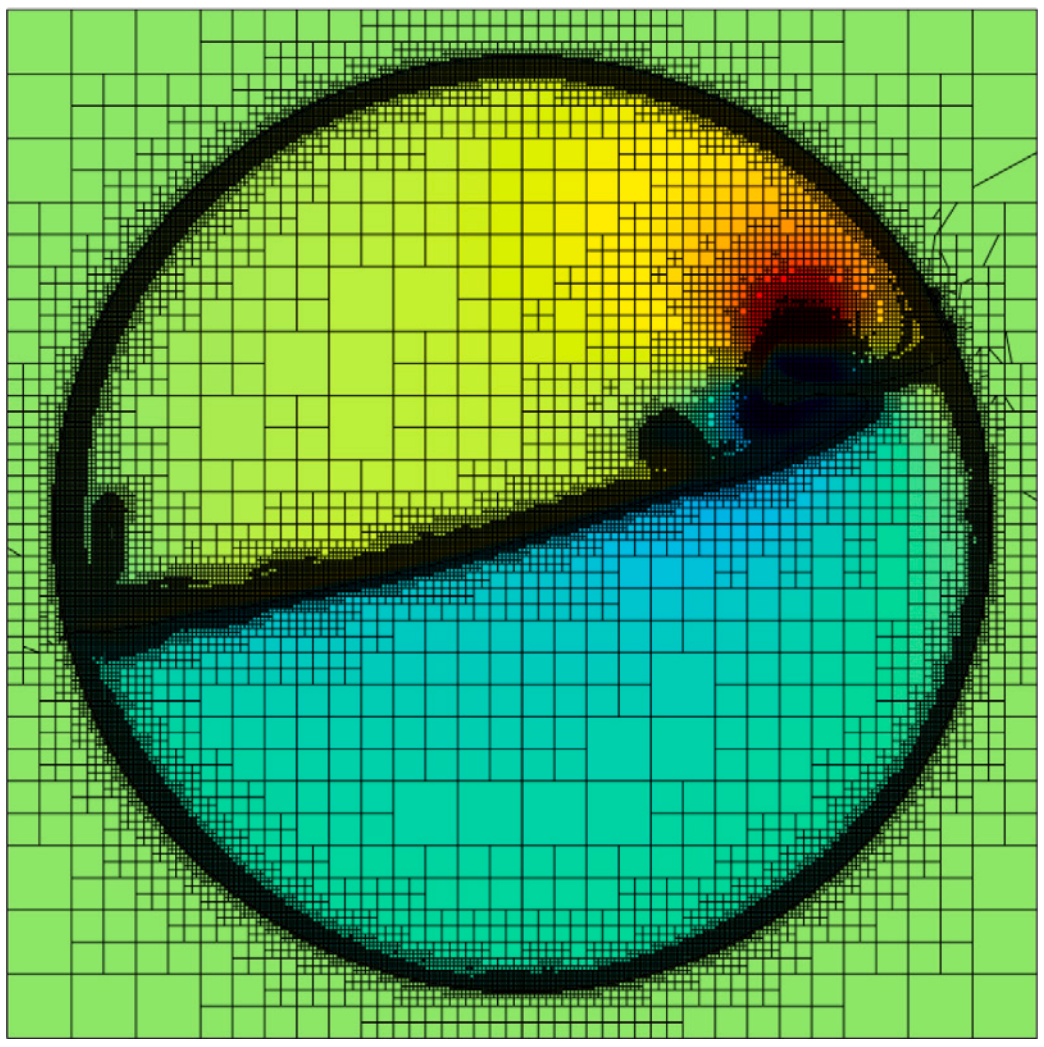

**Fig. 4.** Adaptive quadtree mesh used by SU in the Basilisk VOF simulation of two-phase sloshing in a cylindrical tank, with local refinement near the fluid interface and walls.

### 4.3. UPM

The UPM addressed the problem using a dual strategy. The first method, UPM-FV, employs a finite volume approach within a full 3D computational domain, whereas the second, UPM-SPH, utilizes a 3D setup based on an SPH formulation.

#### 4.3.1. UPM-FV

For the unsteady finite volume computation, a three-dimensional domain was employed, assuming a multiphase incompressible, isothermal flow. The liquid phase (water) is modelled with a constant density of $\rho_1 = 997.561$ kg/m$^3$, while the gas phase (air) is modelled with a constant density of $\rho_2 = 1.18$ kg/m$^3$. Turbulence is addressed using the $k - \epsilon$ scheme and gravitational forces are considered. This assumption simplifies the gas dynamics, as pressure variations within the tank are not expected to significantly affect the gas phase.

A variable time step strategy is used with $\Delta t_{min} = 5 \times 10^{-5}$ s and $\Delta t_{max} = 2.5 \times 10^{-3}$ s. The numerical stability is ensured by maintaining the flow Courant number below 0.2 throughout the simulation. Each simulation uses 20 inner iterations per time step. The total physical time of the simulations is frequency-dependent: 20 s for 0.8 and 1.2 Hz, 15 s for 1.6 Hz, and 10 s for 2.4 Hz.

When the finite volume approach is used the computational domain is discretized using a hexahedral mesh combined with Adaptive Mesh Refinement (AMR) to accurately track the liquid–gas interface. A uniform strategy is applied across all simulated frequencies, utilizing 3 levels of refinement (RL) to maintain high interface resolution. The AMR criteria are updated every 5 time steps to optimize computational efficiency while ensuring that the free surface remains sharp.

To verify the model's sensitivity to cell size and ensure spatial convergence, a grid independence study was performed for the 0.80 Hz case at a 50% fill level (FL). Three meshes with varying base sizes were utilized, all maintaining the 3 levels of refinement. The characteristics of these meshes are detailed in Table 3.

The analysis focuses on the mean amplitude of the Y-Force ($F_y$) and the Y-position of the centre of gravity ($G_y$). To ensure a valid comparison, only stabilized cycles after the initial transient were considered

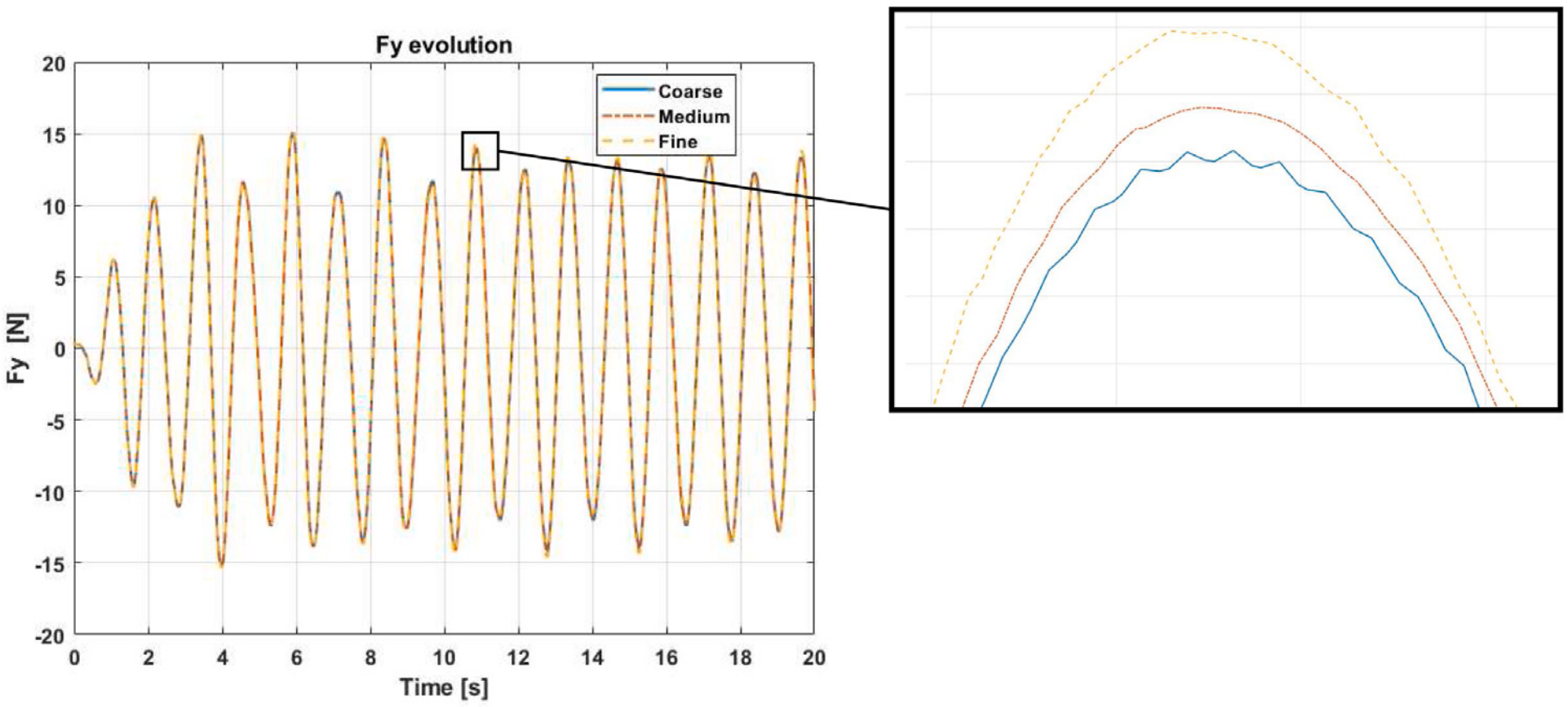

(a) Y-Force ($F_y$)

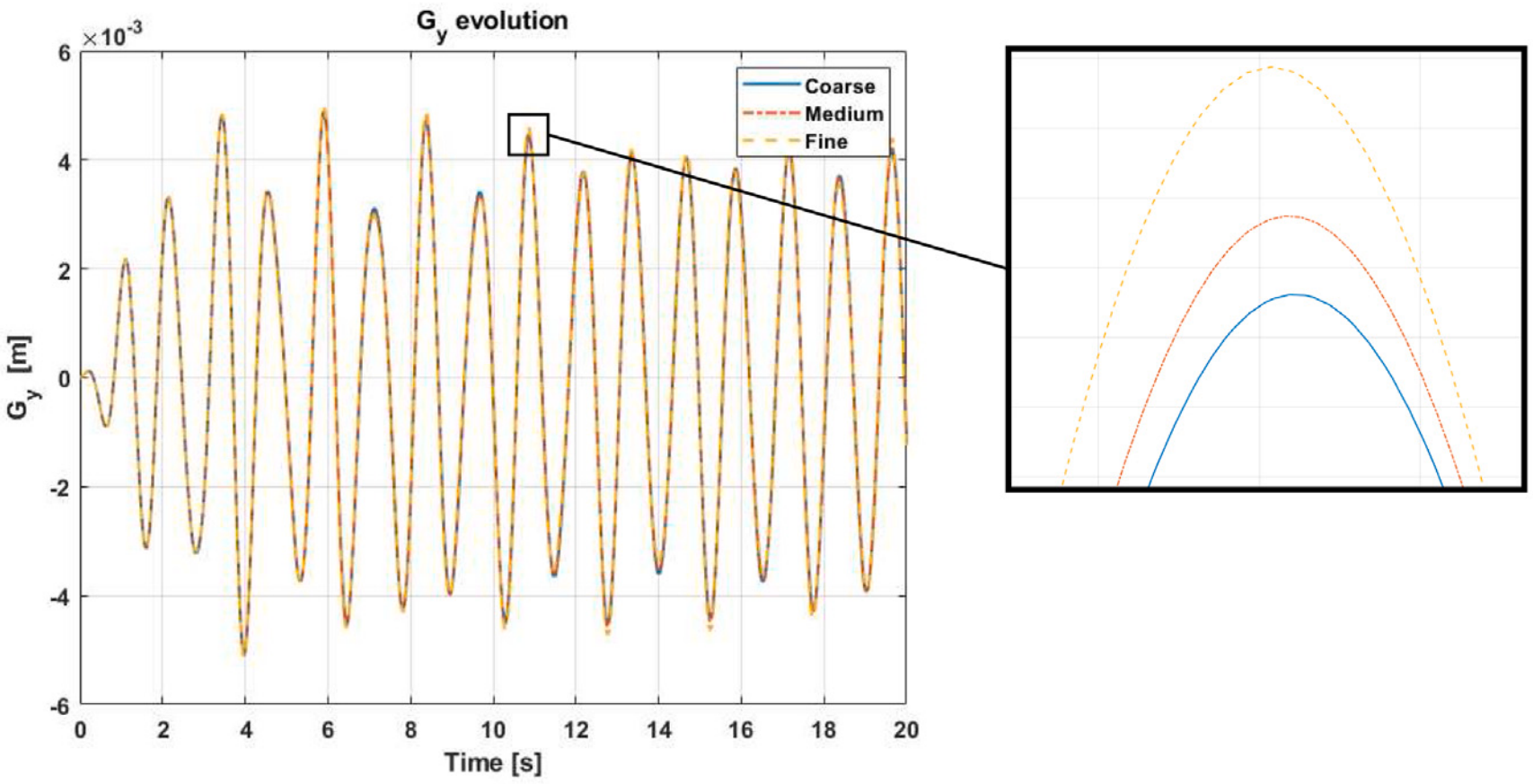

(b) Center of Gravity ($G_y$)

**Fig. 5.** Comparison of the temporal evolution of lateral force and gravity centre position for the grid independence verification performed by the UPM-FV.

**Table 3**
Mesh characteristics for the grid independence study performed by the UPM-FV for the case (0.80 Hz, 50% FL).

| Mesh ID | Base Size (m) | Cells $t = 0$ | Min. Cell (m) | Configuration |
| --- | --- | --- | --- | --- |
| Coarse | $1.00 \times 10^{-2}$ | $\approx 434,000$ | $1.25 \times 10^{-3}$ | – |
| Medium | $5.00 \times 10^{-3}$ | $\approx 1,070,000$ | $6.25 \times 10^{-4}$ | Selected Mesh |
| Fine | $3.00 \times 10^{-3}$ | $\approx 1,742,000$ | $3.91 \times 10^{-4}$ | – |

**Table 4**
Mesh convergence analysis based on the mean amplitudes of the lateral force $F_y$ and horizontal displacement of the centre of gravity $G_y$ with percentage deviation analysis performed by the UPM-FV.

| Mesh | $F_y$ Amp (N) | Err $F_y$ (%) | $G_y$ Amp (mm) | Err $G_y$ (%) |
| --- | --- | --- | --- | --- |
| Coarse | 14.386 | 2.84% | 0.401 | 1.23% |
| Medium | 14.514 | 1.98% | 0.404 | 0.49% |
| Fine | 14.807 | – | 0.406 | – |

**Table 5**
Summary of the fluid properties.

| Property | Phase | Value | Units |
| --- | --- | --- | --- |
| Liquid Density ($\rho_1$) | Water | 997.561 | $kg/m^3$ |
| Liquid Dyn. Viscosity ($\mu_1$) | Water | $8.89 \times 10^{-4}$ | Pa s |
| Gas Density ($\rho_2$) | Air | 1.18 | $kg/m^3$ |
| Gas Dyn. Viscosity ($\mu_2$) | Air | $1.86 \times 10^{-5}$ | Pa s |
| Surface Tension ($\sigma$) | Water-Air | $7.27 \times 10^{-2}$ | N/m |

for the amplitude calculation. Fig. 5 displays the temporal evolution for the three different meshes.

The numerical results and the deviation analysis relative to the Fine mesh are presented in Table 4. The Medium mesh demonstrates sufficient convergence for both variables, with a deviation of 1.98% in $F_y$ and less than 0.5% in $G_y$ compared to the Fine mesh. This configuration provides an optimal balance between accuracy and computational cost.

Following this analysis, the Medium mesh with a base size of $5.00 \times 10^{-3}$ m was selected for the results section of this study. Fig. 6 shows a sectional view of the initial computational grid for the selected case, with the fluid properties given in Table 5.

The Volume of Fluid (VOF) model is employed with the Modified High-Resolution Interface Capturing (HRIC) scheme and second-order discretization. For this study, a **Single-step** criterion is used for the VOF model. This selection is justified by the stringent Courant number requirements imposed to ensure stability during lateral translation, where a single macro-step calculation provides sufficient accuracy for the interface transport.

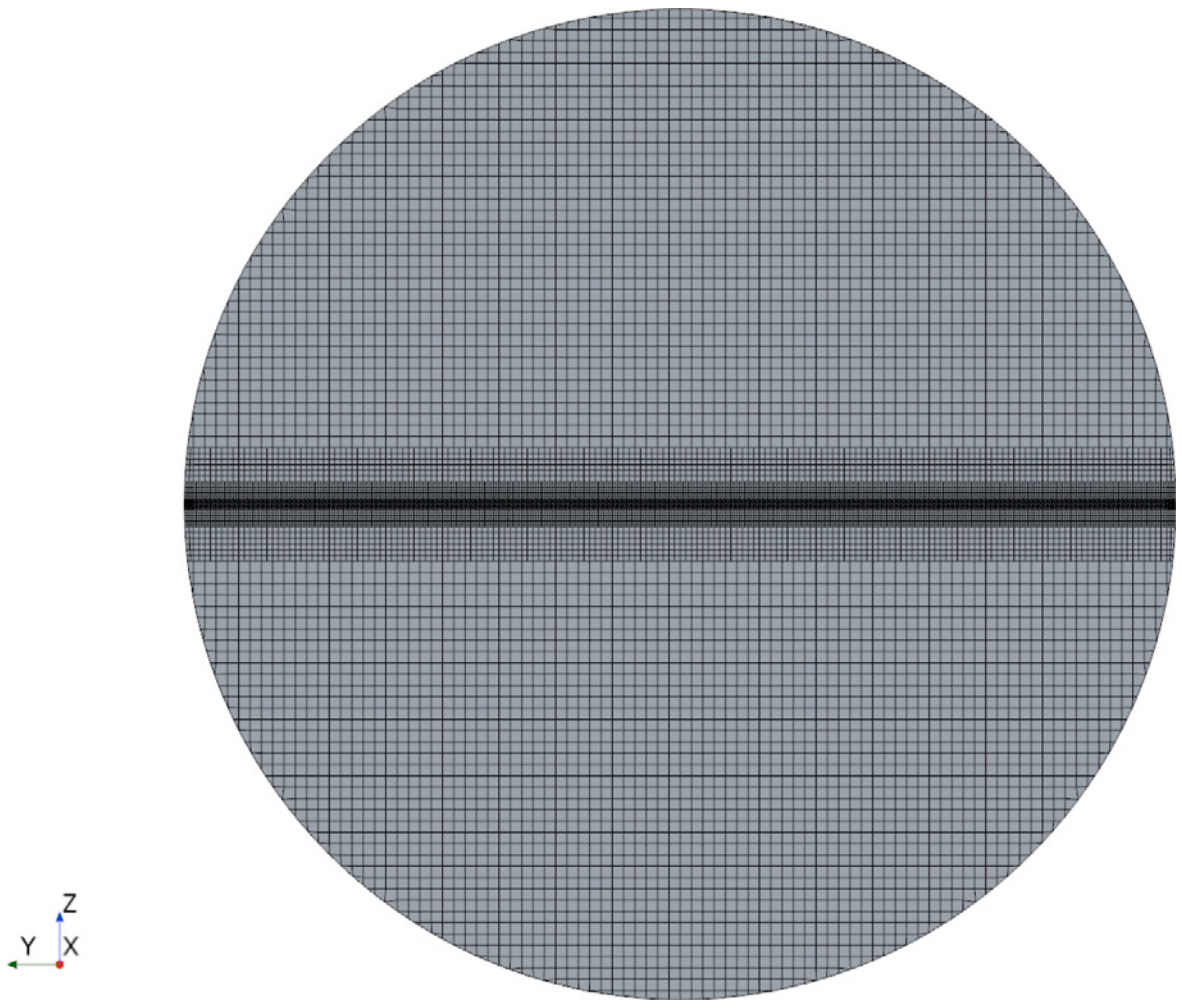

**Fig. 6.** Sectional view of the refined mesh (Medium case) with RL 3 at the interface used by the UPM-FV.

#### *4.3.2. UPM-SPH*

The solver used in this work is the open-source AQUAgpusph [27], based on the weakly-compressible SPH (WCSPH) methodology. AQUAgpusph exploits Graphics Processing Units (GPUs) through OpenCL [27]. All simulations reported here were run on an NVIDIA A100 card, and the corresponding results are referred to by the abbreviation UPM-SPH. For the treatment of solid boundaries, AQUAgpusph relies on the boundary integral method [27,47,48], which allows complex geometries to be handled.

In this work, a weakly-compressible $\delta$-LES-SPH model [32,49,50] is implemented in the AQUAgpusph code. The model combines a Large-Eddy Simulation (LES) Subgrid-Scale (SGS) closure in the momentum equation with a $\delta$-SPH density-diffusion term in the continuity equation. Both contributions employ coefficients based on the local strain-rate tensor, enabling the representation of unresolved turbulent motions while reducing numerical instabilities. Consistently with the weakly-compressible assumption, the artificial speed of sound is set so that the Mach number stays small (typically around 0.1), keeping density variations negligible; a stiffened linear equation of state is used for this purpose [51].

To prevent the formation of voids and the numerical errors caused by particle clustering, a Particle Shifting Technique (PST) is applied [52]; continuity, momentum and volume conservation are preserved by the corresponding advection correction terms [53]. Finally, to mitigate the acoustic pressure waves generated due to the weakly compressibility, particularly after liquid impacts, an acoustic damper term [54] is included.

**Table 6**
The number of grid cells used in 2D and 3D simulations by the UKRI.

| Name | Grid-1 | Grid-2 | Grid-3 |
| --- | --- | --- | --- |
| 2D | 8500 | 34 000 | 76 500 |
| 3D | 255 000 | 2 040 000 | |

#### *4.3.3. Convergence*

To assess the required resolution for the simulations, a convergence study based on the forces is performance. In Fig. 7, three simulations are plotted for the fill level of 75%, $f = 0.8$ Hz, with 20, 30 and 40 particles in the fluid height. This gives around 14k, 50k and 171k fluid particles in 3D each. Clear from the figure is that there is no significant improvement in relation to the forces when increasing the resolution. Nevertheless, in terms of free surface evolution, an improvement was seen with higher resolutions. For this reason, for the cases where just forces were compared, a resolution of between 20–30 particles in the fluid height is used, while for the free surface comparison cases a higher resolution with approximately 60 particles in height was used (around 250k particles).

### *4.4. UKRI*

In this work, the incompressible two-phase flow solver InterFLOW solver [31] that built on the OpenFOAM framework. The solver employs a geometric Volume of Fluid (VoF) approach to capture the interface between two immiscible fluids (i.e. air and water). As such a sharp interface reconstruction is achieved using the isoAdvector scheme [55], which reconstructs the isosurface based on a reconstructed distance function (RDF) combined with a piecewise linear interface construction (PLIC). This approach, referred to as PLIC-RDF [56], achieves second-order convergence on both structured and unstructured meshes. The cases considered exhibit transient behaviour and are sensitive to the configuration of the PIMPLE algorithm. A setup with three outer PIMPLE loops and two inner corrector loops, including the momentum predictor, was found to provide good accuracy with acceptable computational cost. RNG $k$-$\epsilon$ model is used here, which has been successful in similar studies [57–59], and it is found to balance accuracy and grid independence.

Fig. 8 shows the front view of the employed structured grid. Two- and three-dimensional simulations were conducted with the same resolution in circular faces, while in the three-dimensional case the depth of the tank is uniformly discretized. First, a grid independence study in 2D and 3D was conducted for the fill levels of 25% and 50% at the 1.2 Hz excitation frequency. Table 6 shows the number of grid cells used. The hydrodynamic forces computed on these grids are presented in Fig. 9. As shown, there is no significant difference between the grid resolutions used. However, comparing the 2D and 3D results shows that the computed force in 2D has spurious oscillation and over prediction of the peaks for the 50% fill case. As a result the remaining simulations were conducted using the 3D Grid-2 mesh.

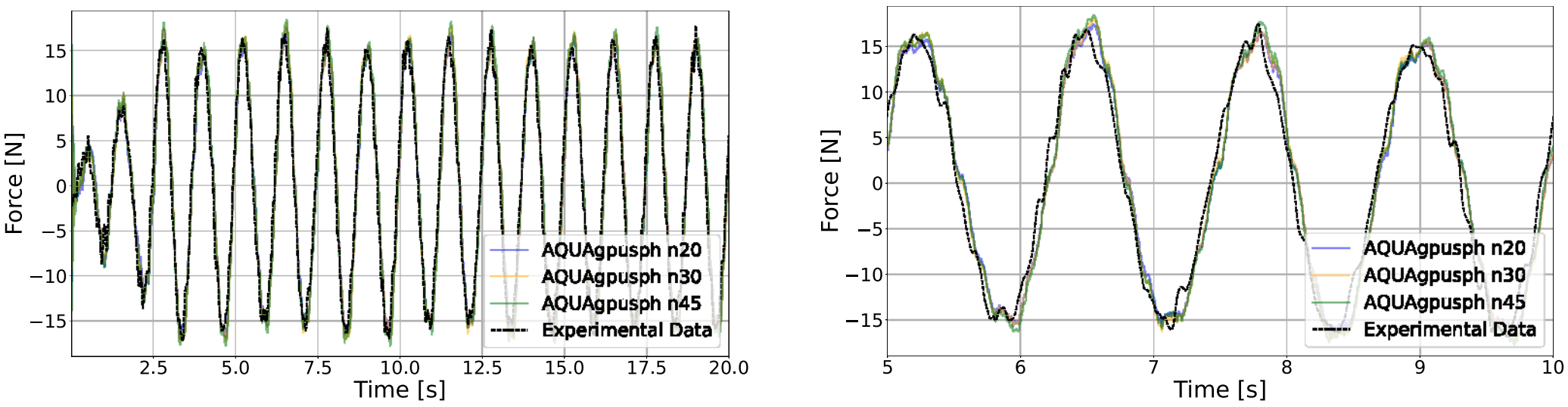

**Fig. 7.** Convergence analysis for fill level 75%, $f_{\text{excitation}} = 0.8$ Hz. The notation nXX means that we have XX fluid particles along the initial liquid height in the central line.

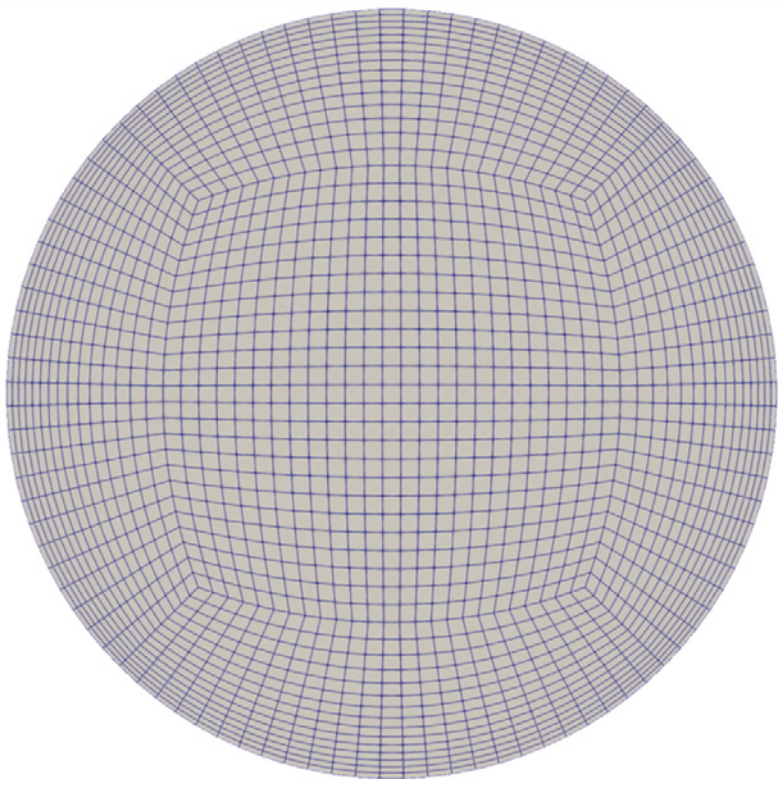

**Fig. 8.** Front view of Grid-1 used by UKRI for the simulation of Angle Martin cases, specifically Grid-1.

### *4.5. DLR*

Like the UKRI-approach, DLR used the TwoPhaseFlow library [31] within OpenFOAM to simulate the sloshing. Specifically, the isothermal VOF-solver interFlow is used in conjunction with the geometrical isoAdvector surface advection model coupled with a Piecewise Linear Interface Calculation (PLIC) reconstruction method. The OpenFOAM version 2206 [33] is employed. The main difference between the approaches is that, in this approach, an unstructured 2D mesh is used which is rapid to generate (Fig. 10). The mesh is relatively coarse and achieves good overall quality with a maximum aspect ratio of 1.6, maximum skewness of 0.48 and a maximum and average orthogonality of 13.3° and 2.6° respectively. No boundary layer refinement is applied, which would become increasingly relevant in a non-isothermal case with conjugated heat transfer with the walls. All wall patches are treated as no-slip for velocity and as zeroGradient for the phase fraction $\alpha$, which is equivalent to a fixed contact angle of 90°.

Water and gas are treated as immiscible, Newtonian phases representing water ($\rho_l = 1000 \text{ kg/m}^3$, $\nu_l = 1 \cdot 10^{-6} \text{ m}^2/\text{s}$) and air ($\rho_g = 1 \text{ kg/m}^3$, $\nu_g = 1.48 \cdot 10^{-5} \text{ m}^2/\text{s}$). Although negligible for most terrestrial sloshing phenomena, surface tension forces at the interface are modelled using the Continuum Surface Force (CSF) formulation with a constant surface tension $\sigma = 0.07$ N/m. A Reynolds-Averaged-Navier–Stokes (RANS) approach was chosen to model turbulence and are solved via the Renormalization Group (RNG) $k - \epsilon$ turbulence model.

The fill level is initialized to the respective fill levels while allowing for non-binary values at the interface to ensure the correct fill level and a smooth interface. To ensure convergence, the time stepping is reduced by various limiters including a maximum Courant number of 0.15. However, occasional numerical oscillations were observed shortly after the initialization. In order to mitigate this disturbance, the simulation was started without lateral acceleration and the acceleration profile was started after 10 s.

A mesh independence study was conducted by running all twelve cases listed in Table 10 on all four meshes listed in Table 7. The reference grid has a grid size of $2.00 \times 10^{-2}$ m. Across all grids, a notable spread in prediction accuracy is observed. This can be seen in Fig. 11, where the peak-to-peak normalized root mean square error is plotted for each Grid. While at least every second case is predicted within 10% accuracy for each. As shown, some cases experience significantly lower accuracies. Even for the finest grid, two cases remain with an uncertainty above 20%. However, it should be noted, that despite only containing as little as 400 cells, even the Reference grid is capable of predicting every second case within 10% accuracy and reaches an average of 14.29%. As a result, this mesh is used for the purpose of the comparing to other codes in the next section. Note that it is expected that the errors due over predicted pressure spikes may be mitigated via signal filtering (which was not done for this work).

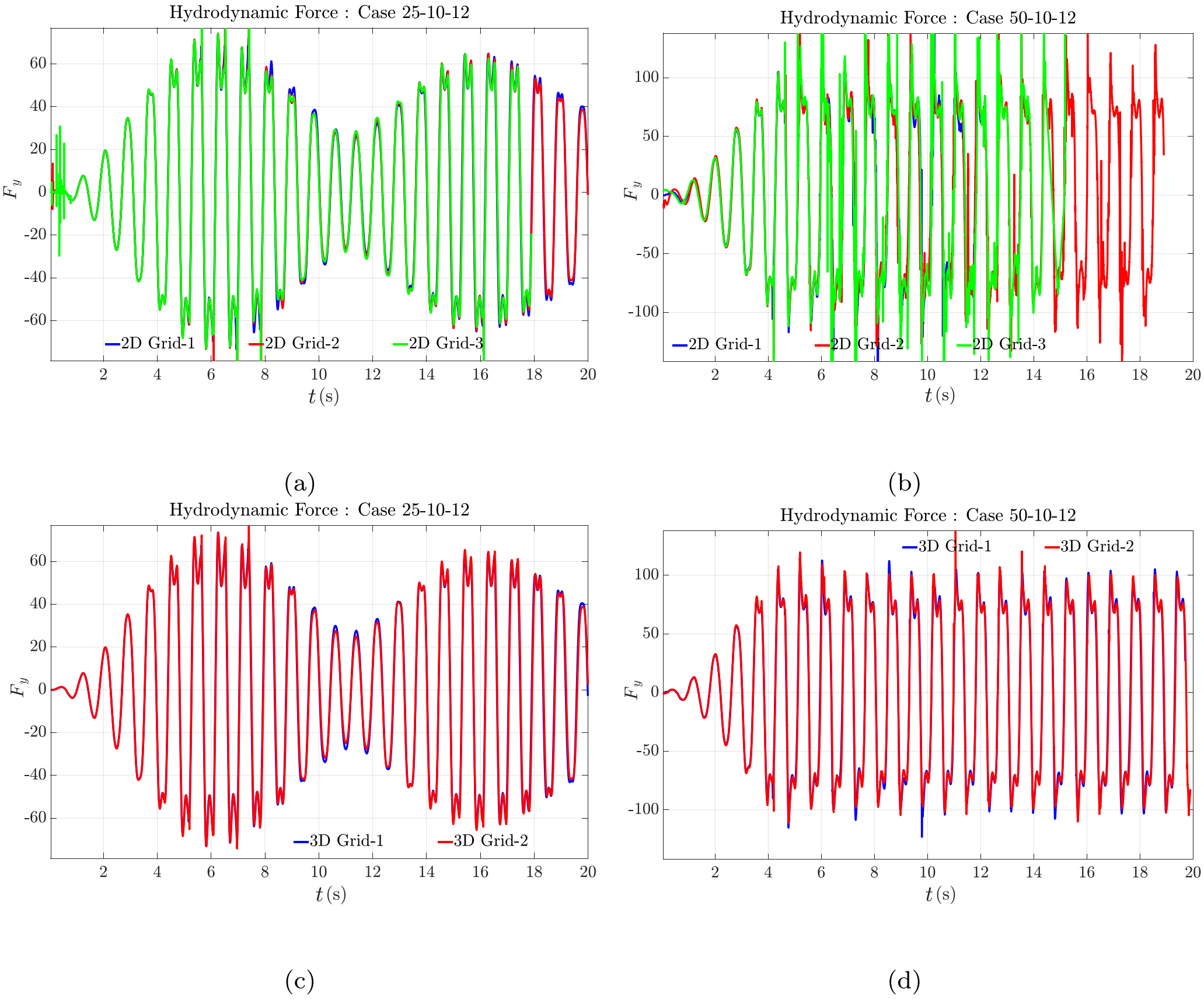

**Fig. 9.** Hydrodynamic force analysis performed by the UKRI for the cases 25% and 1.2 Hz (left) and 50% and 1.2 Hz (right) obtained in 2D (top figures) and 3D (bottom figures).

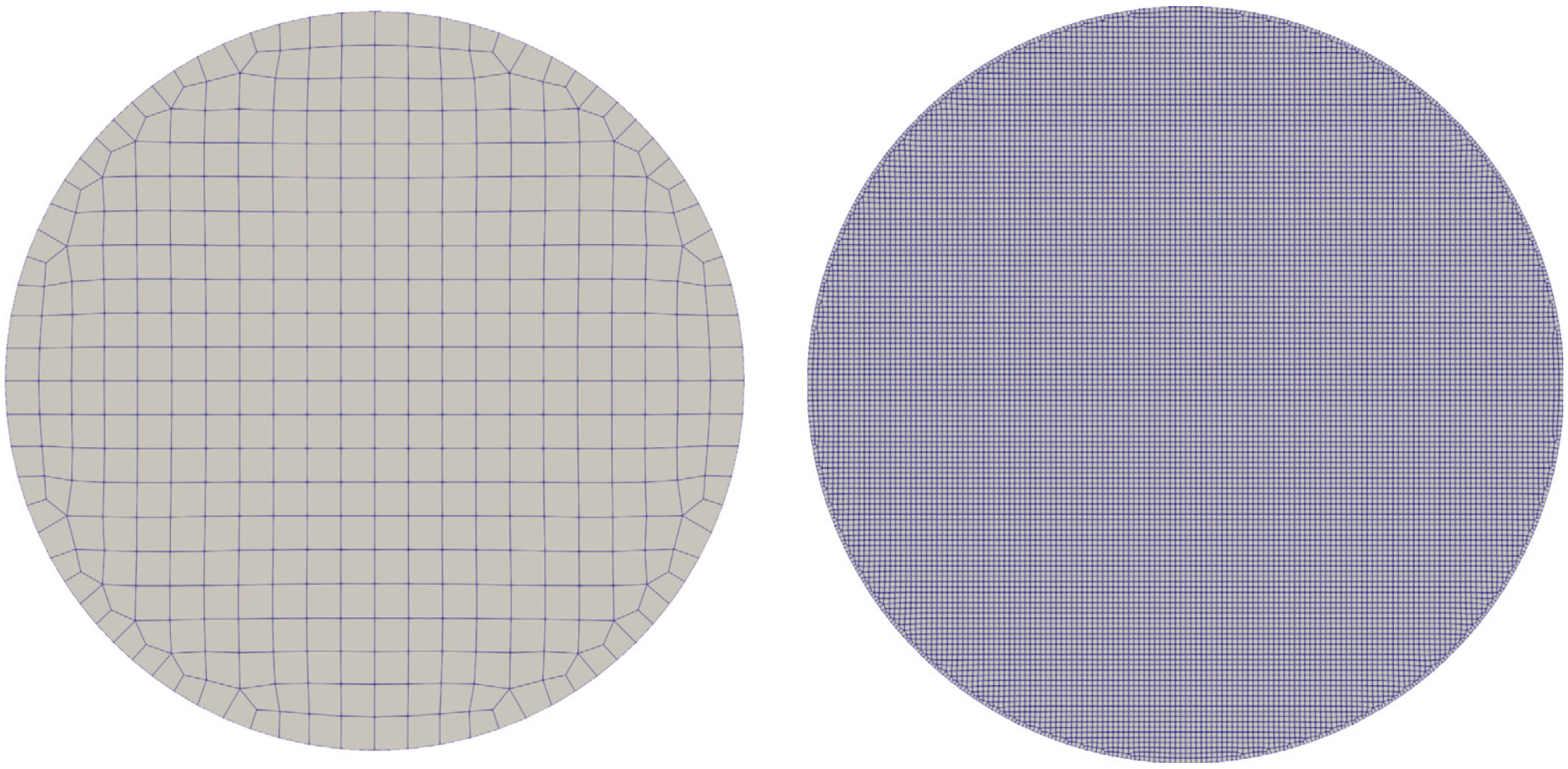

**Fig. 10.** Front view of 2D fully unstructured (a) reference grid (b) finest grid used by DLR.

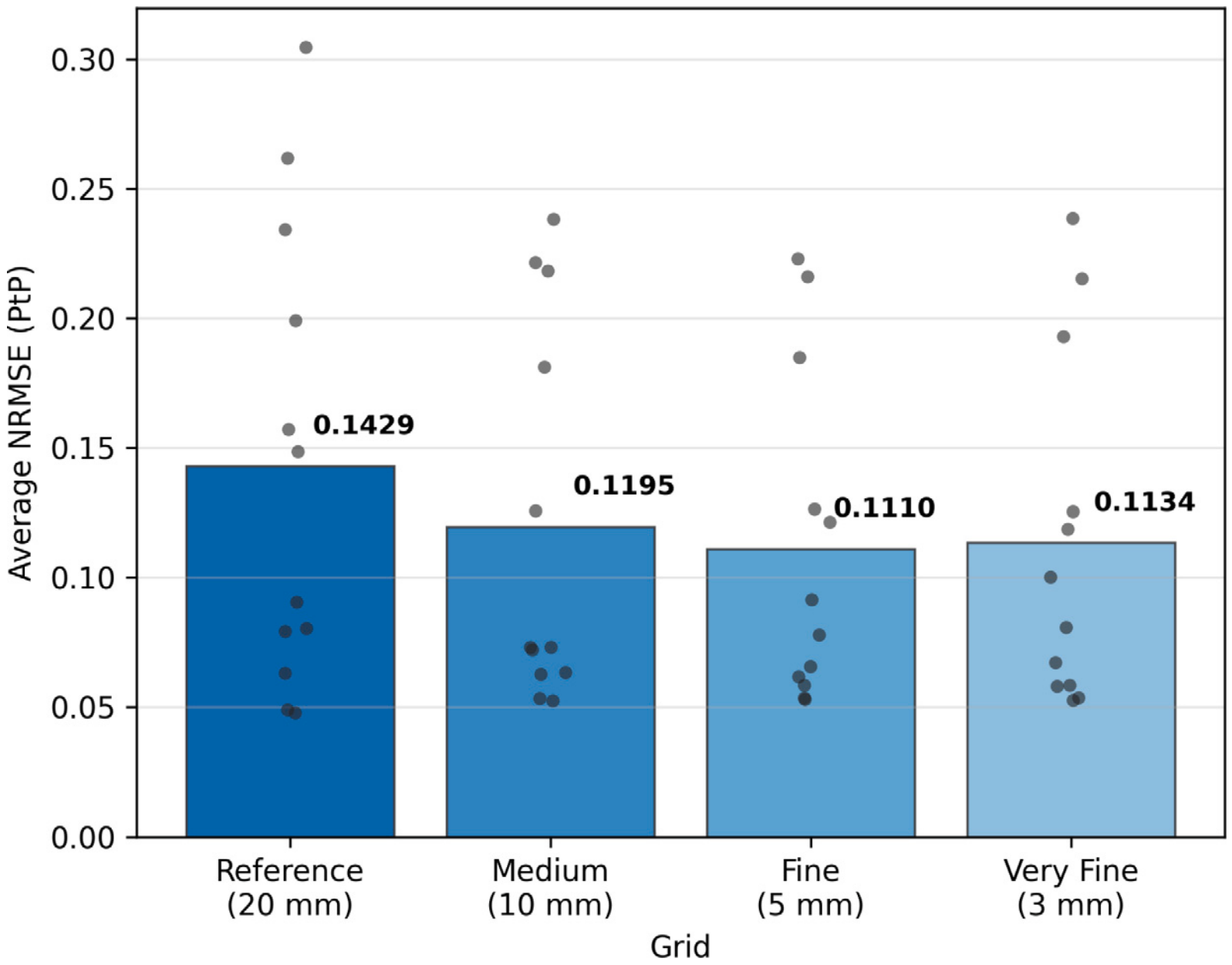

**Fig. 11.** DLR-OpenFOAM normalized root-mean-square errors per grid. Dots represent individual simulations.

**Table 7**
Mesh characteristics for the grid independence study performed by DLR.

| Mesh ID | Base Size (m) | Cells | Configuration |
| --- | --- | --- | --- |
| Reference | $2.00 \times 10^{-2}$ | $\approx 400$ | Selected Case |
| Medium | $6.25 \times 10^{-3}$ | $\approx 1,600$ | – |
| Fine | $3.91 \times 10^{-3}$ | $\approx 6,300$ | – |
| Finest | $3.91 \times 10^{-3}$ | $\approx 17,000$ | – |

## *4.6. UCT*

### *4.6.1. Solver parameters*

The Elemental AlphaFlow® [28] solver is used due to its suitability to accurate slosh modelling [21,60–62]. This is a finite volume code which employs vertex-centred discretization [63,64] in conjunction with the HiRAC VOF [65] scheme, and offers VOF accuracy similar to modern geometric reconstruction schemes [66]. To achieve accurate slosh modelling without the need for particularly fine meshes, a high-order accurate interface PLIC reconstruction scheme [67,68] is employed. This allows semi-analytical integration of acceleration related pressures over the interface. The liquid–gas interface is initialized to machine precision accuracy via the AGI tool [69] and turbulence modelled using the large eddy simulation (LES) turbulence scheme based on Smagorinsky–Lilly (SGS) [70]. No filtering of computed results is performed.

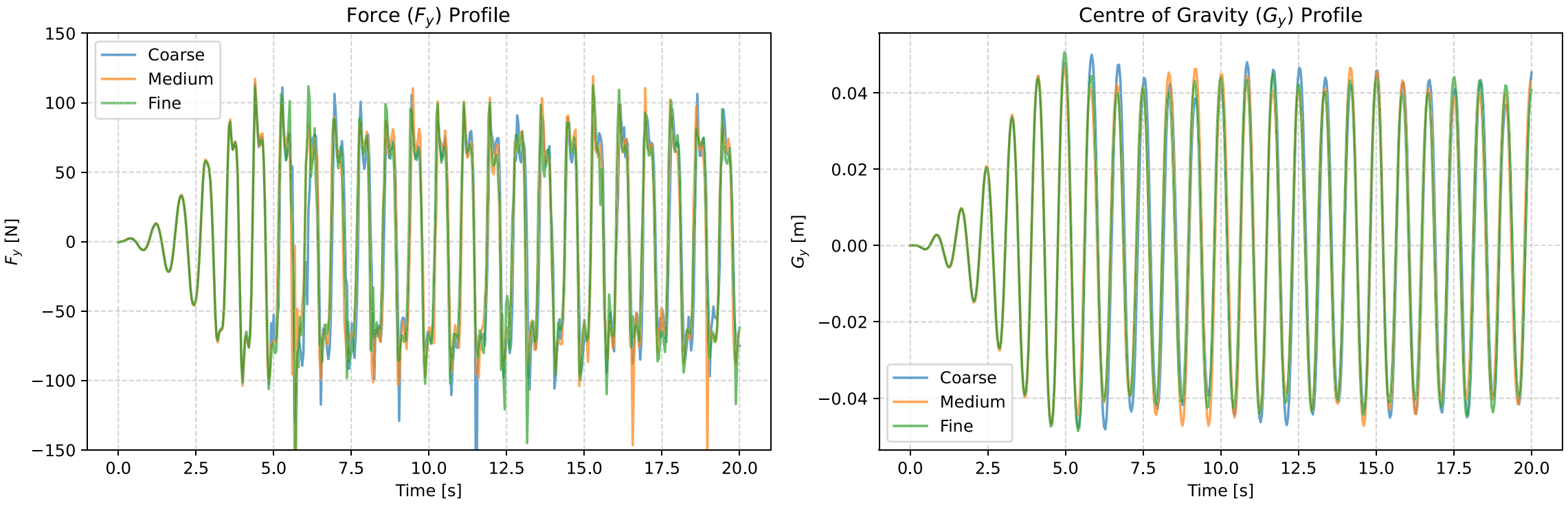

**Fig. 12.** Temporal evolution of the lateral forces (left) and horizontal position of centre of gravity (right) for the grid independence study performed by UCT.

**Table 8**
Mesh characteristics for the grid independence study.

| Mesh | Cells | $\Delta x$ [mm] | $D/\Delta x$ [–] |
| --- | --- | --- | --- |
| Coarse | 12,580 | 3.41 | 128.4 |
| Medium | 28,672 | 2.27 | 192.5 |
| Fine | 52,500 | 1.67 | 262.3 |

**Table 9**
Calculated root mean square of the lateral force and horizontal position of gravity.

| Mesh | $F_y$ RMS (N) | $G_y$ RMS (mm) |
| --- | --- | --- |
| Coarse | 62.946 | 29.767 |
| Medium | 63.256 | 29.134 |
| Fine | 63.229 | 28.912 |

### *4.6.2. Mesh strategy and grid independence*

With reference to the geometry described in Section 3, a static 2D mesh was created for the computational domain. Three levels of refinement were considered for all the selected cases, each utilizing an O–H structured grid similar to that employed by UKRI and shown in Fig. 8. A grid independence study was conducted to select the appropriate mesh to use for all simulation cases with-out the need to re-generate the mesh for different excitation frequencies and fill levels. Table 8 details the characteristics of the three refinement levels, including the cell count, average element size ($\Delta x$) and spatial resolution $D/\Delta x$, where $D$ is the tank diameter.

The grid sensitivity study was performed for the 1.2 Hz, 50% fill level (FL) case as this configuration exhibited large slosh induced pressure spikes due proximity to the natural frequency. The study compares the mesh sensitivity of the root-mean-square (RMS) of the computed lateral force ($F_y$) and the horizontal position of the centre of gravity ($G_y$), presented in Fig. 12, and defined as

$$\phi_{RMS} = \sqrt{\frac{1}{T} \int_0^T \phi_y^2(t)dt}. \tag{3}$$

Here $\phi$ is one of the metrics chosen for the study (force or centre of gravity), and $T$ is the total time period over which the RMS is calculated.

For the selected case, various instances of spurious over-prediction of force peaks were observed, also noted in Section 4.4. It was shown that 3D simulations reduce the occurrence of these peaks; however, this comes at substantially greater computational cost. The 2D simulations were therefore retained for this project, as they capture the dominant flow physics with good accuracy, as demonstrated in Section 5. The horizontal position of the centre of gravity provides an additional and more stable measure for assessing mesh convergence. The corresponding RMS values are reported in Table 9.

Both the coarse and medium meshes demonstrate convergence in $F_y$, while the medium mesh exhibits less than 1% difference in both $F_y$ and $G_y$, indicating mesh-independent behaviour. Despite this, the fine mesh was adopted for the remainder of the results presented in Section 5, as it provides the most accurate representation of the force evolution while maintaining an acceptable computational cost. As noted previously the simulation data files were produced from the solver output files without resampling or filtering. Videos of the experimental sloshing tests for all the cases computed in the report are available here.

## 5. Results

In order to compare the performance of the different numerical tools, measurements of different physical quantities were selected to have a complete characterization of the sloshing simulations. All cases share a sinusoidal excitation with an amplitude of $A = 10$ mm; the variables being modified are the frequency and the tank's fill level. Three fill levels have been selected 25%, 50%, and 75% in terms of volume fill ratio. Inputs for the numerical simulations were the experimental displacement, velocity and acceleration time series of the tank and identical for every participant. The experimental displacement was directly measured while velocity and acceleration were numerically derived and filtered ensuring consistency with the displacement. The variables used for comparison were the horizontal force between the fluid and the tank $F_y$ and its frequency spectrum, the evolution in time of the maximum water level measured at any point of the free surface $\Delta h(t)$, the horizontal displacement of the centre of gravity $G_y$ and finally some snapshots at relevant instants to be compared with experiments.

The following subsections describe the cases modelled and compare the results obtained with the various numerical tools. In order to have a better perspective of the dynamic response of the system the comparisons are done in terms of non-dimensional values, which are defined next.

### *5.1. Horizontal forces*

Based on the experience gained during the experimental phase and the subsequent verification of the slosh natural frequencies, a test matrix was created which consists of the 12 cases listed in Table 10. The test matrix is composed of three fill levels each of which are paired with four excitation frequencies: 0.8 Hz (below the first natural frequency), 1.2 Hz (close to the first natural frequency), 1.6 Hz (middle frequency between resonances) and 2.4 Hz (close to the second natural frequency).

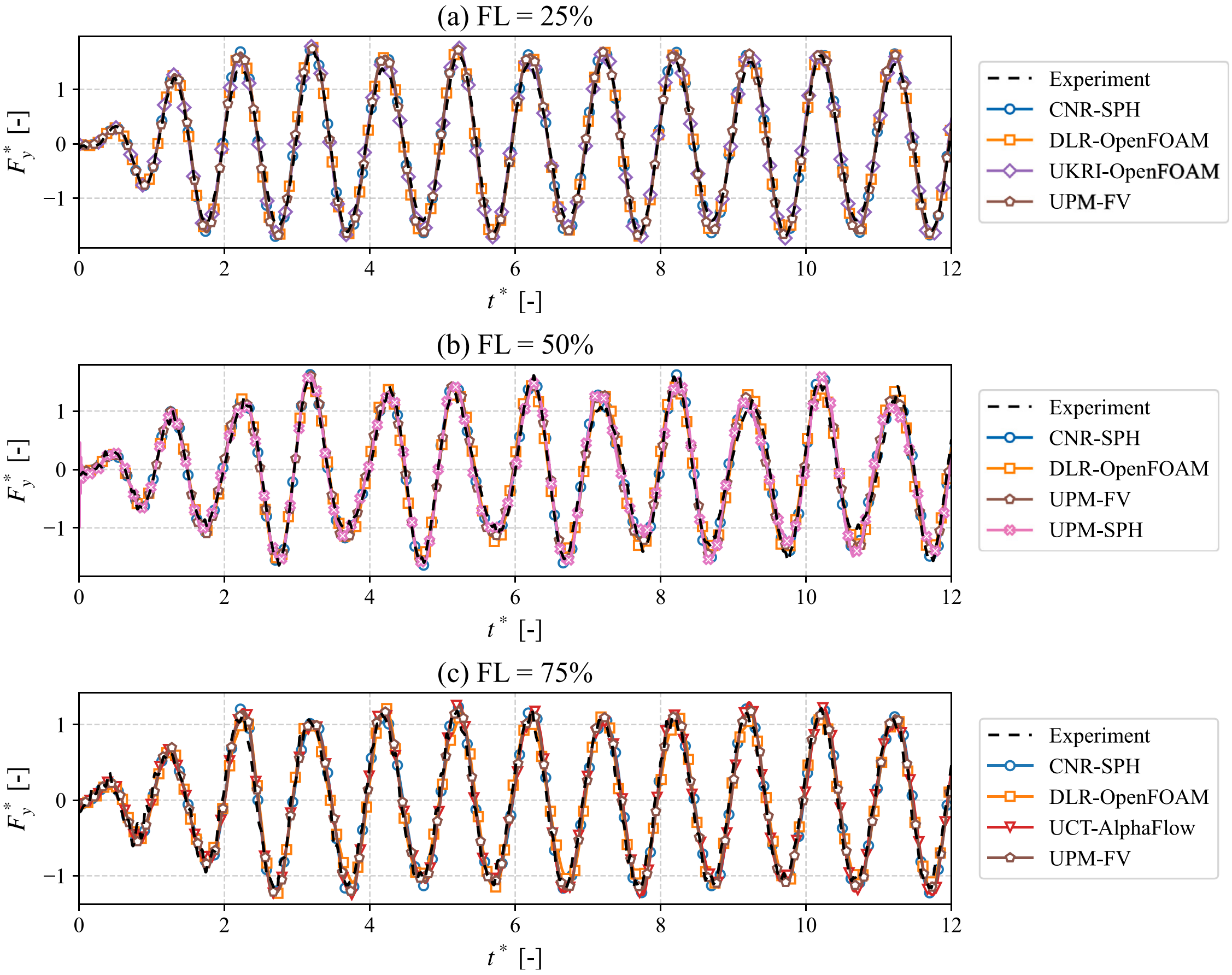

**Fig. 13.** Comparison of the horizontal force for $A = 10$ mm and $f = 0.8$ Hz at different fill levels: (a) FL = 25%, (b) FL = 50%, and (c) FL = 75%.

**Table 10**
List of test cases for the horizontal force comparisons.

| Case | Amplitude (mm) | Frequency (Hz) | fill level % |
| --- | --- | --- | --- |
| 1 | 10 | 0.8 | 25 |
| 2 | 10 | 0.8 | 50 |
| 3 | 10 | 0.8 | 75 |
| 4 | 10 | 1.2 | 25 |
| 5 | 10 | 1.2 | 50 |
| 6 | 10 | 1.2 | 75 |
| 7 | 10 | 1.6 | 25 |
| 8 | 10 | 1.6 | 50 |
| 9 | 10 | 1.6 | 75 |
| 10 | 10 | 2.4 | 25 |
| 11 | 10 | 2.4 | 50 |
| 12 | 10 | 2.4 | 75 |

The horizontal force histories predicted by the different codes will be compared with the experimental results post processed using Eq. (A.6). As part of this the instantaneous horizontal forces, $F_y$, are normalized by the characteristic inertial force contribution, based on the total liquid mass and the peak tank acceleration:

$$F_y^* = \frac{F_y}{\rho V_L A \omega^2}. \tag{4}$$

Here the liquid volume $V_L$ is calculated as $V_L = \mathrm{FL}(\%)\frac{\pi D^2 L}{400}$. This normalization corresponds to the inertial force that would be obtained if the entire liquid mass moved rigidly with the tank. The physical time, $t$, is normalized using the forcing oscillation period $T = 1/f$, with $f$ the forcing oscillation frequency as:

$$t^* = \frac{t}{T}. \tag{5}$$

Additionally, the excitation frequency, $f$, is normalized by the system's first natural frequency at 50% fill level (FL = 50%), $f_1^{50\%}$, to evaluate the dynamic response relative to resonance:

$$f^* = \frac{f}{f_1^{50\%}}. \tag{6}$$

Following the methodology presented in [25] and the experimental campaign described in [23], here the first slosh mode at 50% fill is approximated by the value $f_1^{50\%} = 1.2$ Hz.

In the interest of clarity, only the best four numerical force histories are plotted in Figs. 13 to 16 and compared to the experimental measurements. Fig. 13 shows the numerical comparison with the experimental results for the lowest frequency tested $f = 0.8$ Hz. As this low excitation frequency is significantly removed from the first natural mode, very little free surface deformation occurs and consequently the horizontal force $F_y^*$ follows the frequency of the excitation for all three fill levels.

When the excitation frequency is increased to 1.2 Hz, which is close to the first natural frequency for all fill levels, the free surface breaks and violent sloshing phenomena appear in the flow. Fig. 14 shows that the non-dimensional force increases 5 times at some fill levels compared to that measured at $f = 0.8$ Hz. In contrast to the latter frequency, the force signals present what Peregrine [71] called a “churchroof” shape at the maximum and minimum force values, this is due to the free surface breakup commonly observed during violent wave impacts. As the excitation frequency $f = 1.2$ Hz is closer to the natural frequency in the 50% case than in the other two fill levels, we can observe some signal modulation, also known as beating phenomenon, for the 25% and 75% fill levels. This can be interpreted as a signal with an angular frequency equal to the average of the excitation and the free-surface oscillation frequency, as discussed by Faltinsen [72]. With the exception of some force peaks produced by the local pressure field solution of the Poisson equation that typically appears in the FV solvers, we conclude from the figure that the dominant component of the sloshing force for this violent case was accurately approximated by most of the numerical tools.

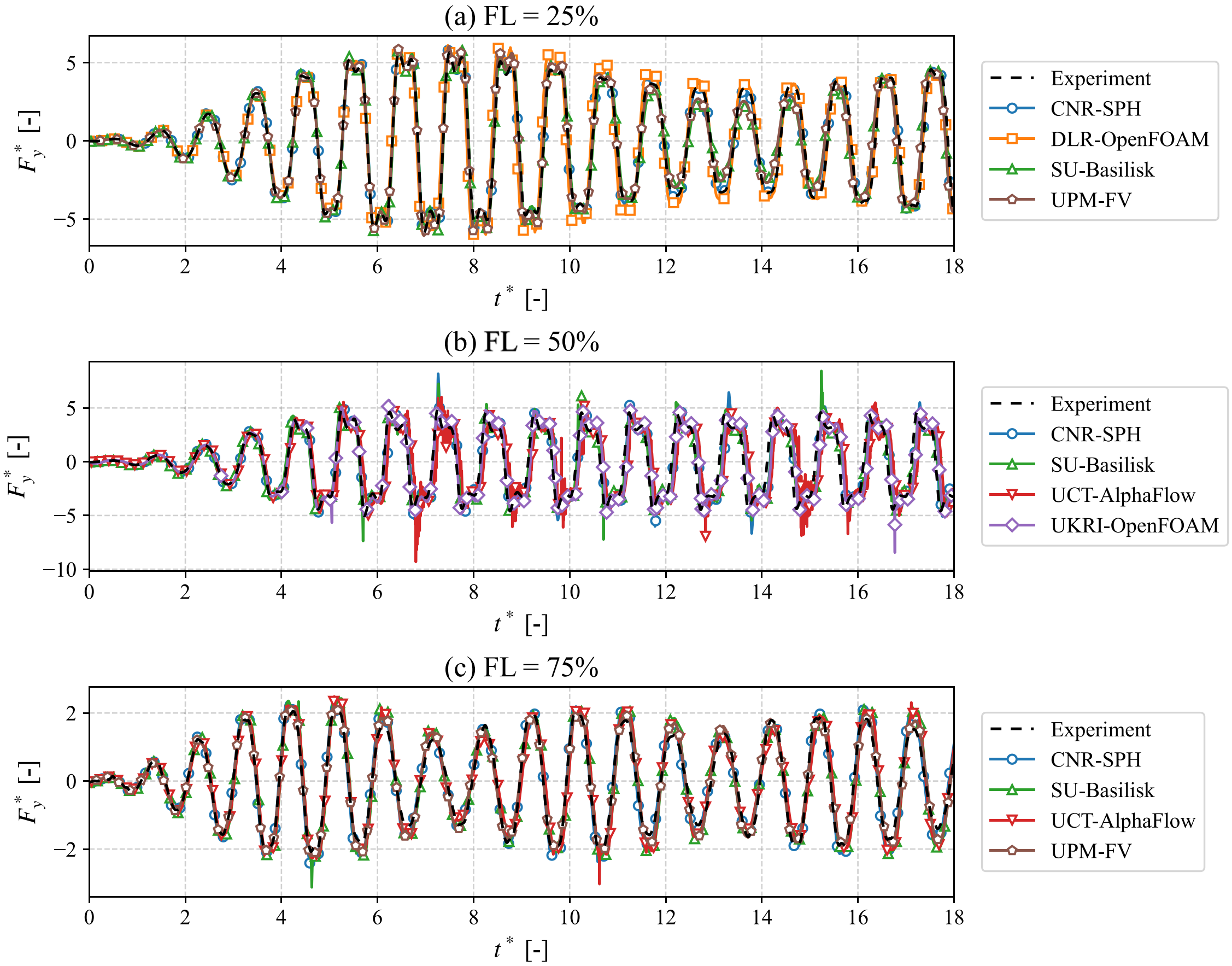

**Fig. 14.** Comparison of the horizontal force for $A = 10$ mm and $f = 1.2$ Hz at different fill levels: (a) FL = 25%, (b) FL = 50%, and (c) FL = 75%.

The third frequency tested for the three fill levels is $f = 1.6$ Hz, with the resulting normalized slosh forces shown in Fig. 15. This frequency is in the middle of the two natural frequencies detected. For the two lowest fill levels, the force signal follows the excitation frequency with little modulation and the numerical codes present a good match with the experiments. For the largest fill level a more complex signal with double peaks at the maxima is observed for which only a few numerical models are accurate.

The slosh forces for the highest excitation frequency, which is close to the second natural mode, is given in Fig. 16. For this case a larger number of numerical models show lower accuracy for the 25% fill level, as the free surface exhibits a complex degree of deformation. This results in long period modulation with a node at circa $t^* = 15$ due to compact 3D flow characteristics [6]. The other two cases with higher fill levels show more regular forces, and all numerical models fair better in computing the slosh forces.

The numerical models performance in reproducing the experimental measurements of $F_y$ are quantitatively assessed in Fig. 17 using a normalized root-mean-square error (nRMSE):

$$\text{nRMSE} = \frac{\sqrt{\frac{1}{N} \sum_{i=1}^{N} \left(F_{\text{exp},i} - F_{\text{sim},i}\right)^2}}{F_{\text{exp,max}} - F_{\text{exp,min}}}. \tag{7}$$

where $N$ is the total number of evaluated data points (corresponding to the entirety of the experimental signal), $F_{\text{exp},i}$ and $F_{\text{sim},i}$ represent the normalized experimental and interpolated numerical forces at the $i$th time instance, respectively. The denominator $F_{\text{exp,max}} - F_{\text{exp,min}}$ denotes the range of the experimental force. We observe that for the frequencies far from the natural values i.e., $f = 0.8$ Hz ($f^* = 0.67$) and $f = 1.6$ Hz ($f^* = 1.33$), the nRMSE is below 10% for all numerical models, with a median below 5% for FL $\leq$ 50%. On the other hand, when the excitation frequencies are close to the natural values $f = 1.2$ Hz ($f^* \approx 1$) and $f = 2.4$ Hz ($f^* = 2$) very few cases present nRMSE below 5% and the median error can be as high as 20%. It is worth mentioning for the case $f = 1.2$ Hz ($f^* \approx 1$) with 50% fill level, four codes yield an nRMSE $\geq$ 20% and the one that best performs is close to 10%.

In Fig. 18, the $F_y$ amplitude spectra calculated with a Fast Fourier Transform (FFT) analysis, for the four frequencies studied, are presented for a fill level of 50%. As previously, only the four most accurate codes are plotted for clarity. The spectral frequencies $f_s$ were normalized using the excitation frequency as $f_s/f$. The spectrum always presents a dominant peak at $f_s/f = 1$, with multiples of this frequency also present but with lower amplitudes. Two specific peaks should not be missed. The first one is observed for the case with $f = 0.8$ Hz, where a peak is present at 1.6. This implies a dimensional frequency of $f \approx 1.2$ Hz $\approx f_1^{50\%}$, which is close to the first resonant frequency, confirming the modulated beating behaviour shown in Fig. 13(b). Something similar happens for $f = 1.6$ Hz where a local peak appears at 0.75. This similarly yields a frequency of $f \approx 1.2$ Hz $\approx f_1^{50\%}$ which corresponds to the first natural mode. This analysis shows that the numerical models are able to reproduce the entire frequency content of the $F_y$ experimental signals consistently.

### *5.2. Free surface elevation*

In this section all numerical codes are compared in terms of the predicted time evolution of the liquid surface maximum height. As some of the slosh cases were characterized by splashing and free surface breaking, only cases were selected for which the free surface remained intact (see Table 11). This process is significantly more complex to what was done previously as the maximum free surface height is not fixed in space.

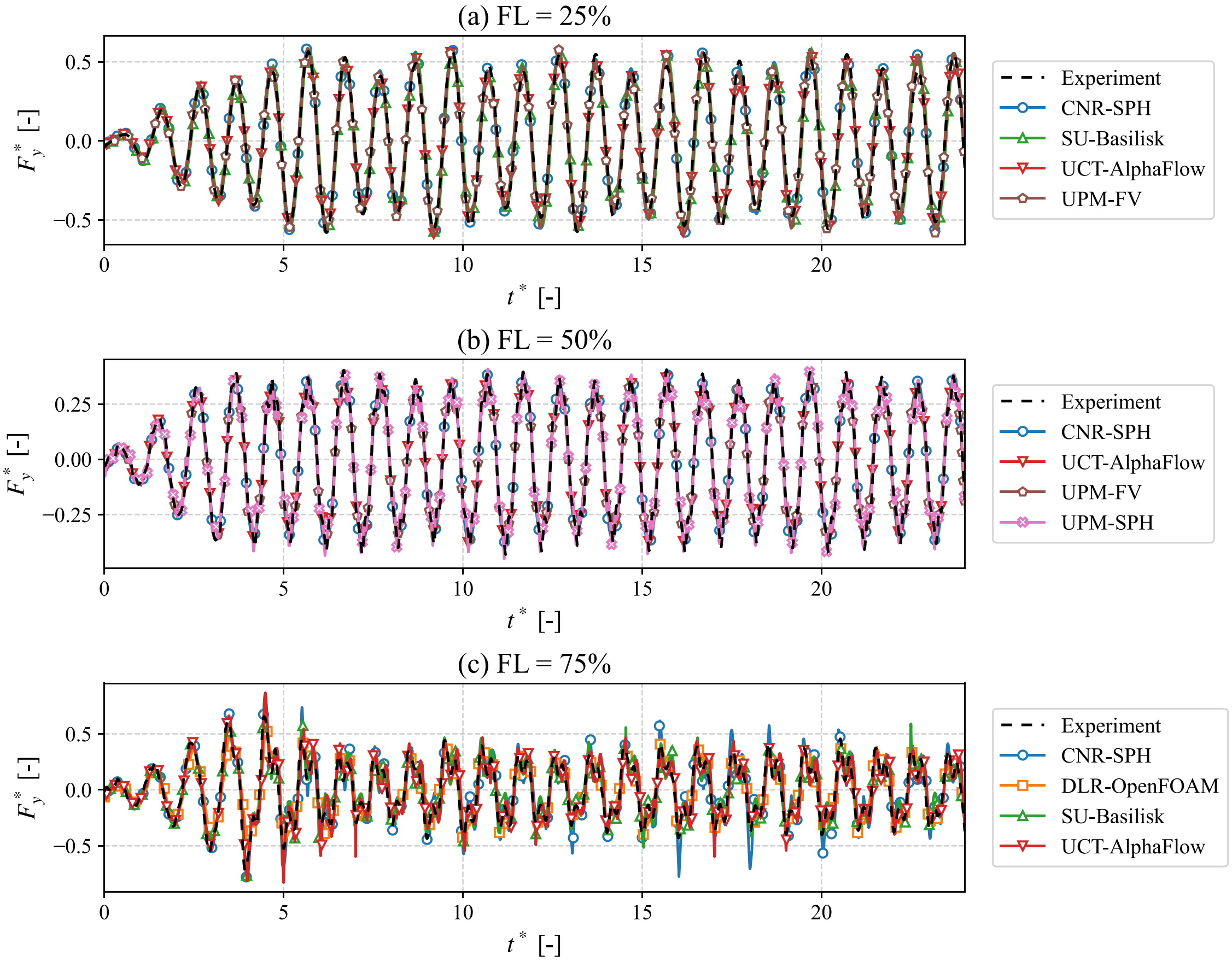

**Fig. 15.** Comparison of the horizontal force for $A = 10$ mm and $f = 1.6$ Hz at different fill levels: (a) $\mathrm{FL} = 25\%$, (b) $\mathrm{FL} = 50\%$, and (c) $\mathrm{FL} = 75\%$.

Despite the availability of videos for the conducted experiments, the camera resolution was not comparable to the mesh size used in the numerical calculations. As a result, the recordings cannot support a quantitative comparison of the free-surface evolution. Therefore, all numerical results were instead compared against CNR-SPH results, which yielded the best overall agreement with the experimental force measurements in the previous section. As a result this comparison measures scatter between codes rather than agreement with measurement. CNR-SPH is therefore used only as a common reference to quantify inter-code variability, and differences relative to CNR-SPH should not be interpreted as errors with respect to the physical solution. For this reason, a separate normalized root-mean-square error ($\mathrm{nRMSE}_{\mathrm{CNR}}$) is defined as a metric to quantitatively analyse these differences

$$\mathrm{nRMSE}_{\mathrm{CNR}} = \frac{\sqrt{\frac{1}{N}\sum_{i=1}^{N}\left(X_{\mathrm{CNR},i} - X_{\mathrm{sim},i}\right)^2}}{X_{\mathrm{CNR,max}} - X_{\mathrm{CNR,min}}} \tag{8}$$

where $X$ denotes either the dimensionless free-surface elevation $\Delta h^*$ or the dimensionless centre-of-mass position $G_y^*$. The subscript CNR identifies the CNR-SPH results used as the reference solution.

The maximum free-surface elevation relative to its initial still-water position, $\Delta h$, is analysed next. The corresponding dimensionless elevation is defined as

$$\Delta h^* = \frac{\Delta h}{D} \tag{9}$$

In Fig. 19 the cases FS1, FS2 and FS3 are presented, which correspond to the lowest frequency of excitation $f = 0.8$ Hz at the three fill levels. The CNR-SPH results are shown together with the three codes that produced the most similar height values. We can observe that for the lowest fill level, all the numerical predictions remain very close to each other. However, the higher fill levels of 50% and especially 75% show increasing differences, which is consistent to that seen for $F_y$ (Section 5.1). For the cases FS4 and FS5, where the excitation frequency is increased to $f = 1.6$ Hz, the numerical predictions have less variability as shown in Fig. 20. As summary, Fig. 21 presents the $\mathrm{nRMSE}_{\mathrm{CNR}}$ for all codes as they compare to the CNR-SPH result. We can observe that most of the codes $\mathrm{nRMSE}_{\mathrm{CNR}}$ values are above 10% for the five cases. Further, only the UCT-AlphaFlow and UPM-FV solvers remained consistently below 15%.

**Table 11**
List of test cases for the free surface elevation and centre of mass were compared.

| Case | Amplitude (mm) | Frequency (Hz) | Fill level % |
| --- | --- | --- | --- |
| FS1 | 10 | 0.8 | 25 |
| FS2 | 10 | 0.8 | 50 |
| FS3 | 10 | 0.8 | 75 |
| FS4 | 10 | 1.6 | 25 |
| FS5 | 10 | 1.6 | 50 |

### 5.3. Horizontal position of the centre of mass

Another parameter that is of considerable importance for sloshing applications [73] is the displacement of the centre of mass of the liquid. Due the analysed tank being under sway forcing a comparison was carried out only using the horizontal displacement of the centre of mass $\mathrm{G}_y$ in the tank frame of reference. The five compact cases mentioned in Table 11 were used for the comparison. The instantaneous $\mathrm{G}_y$, with $\mathrm{G}_y = 0$ m at quiescence, is non-dimensionalized by the tank diameter,

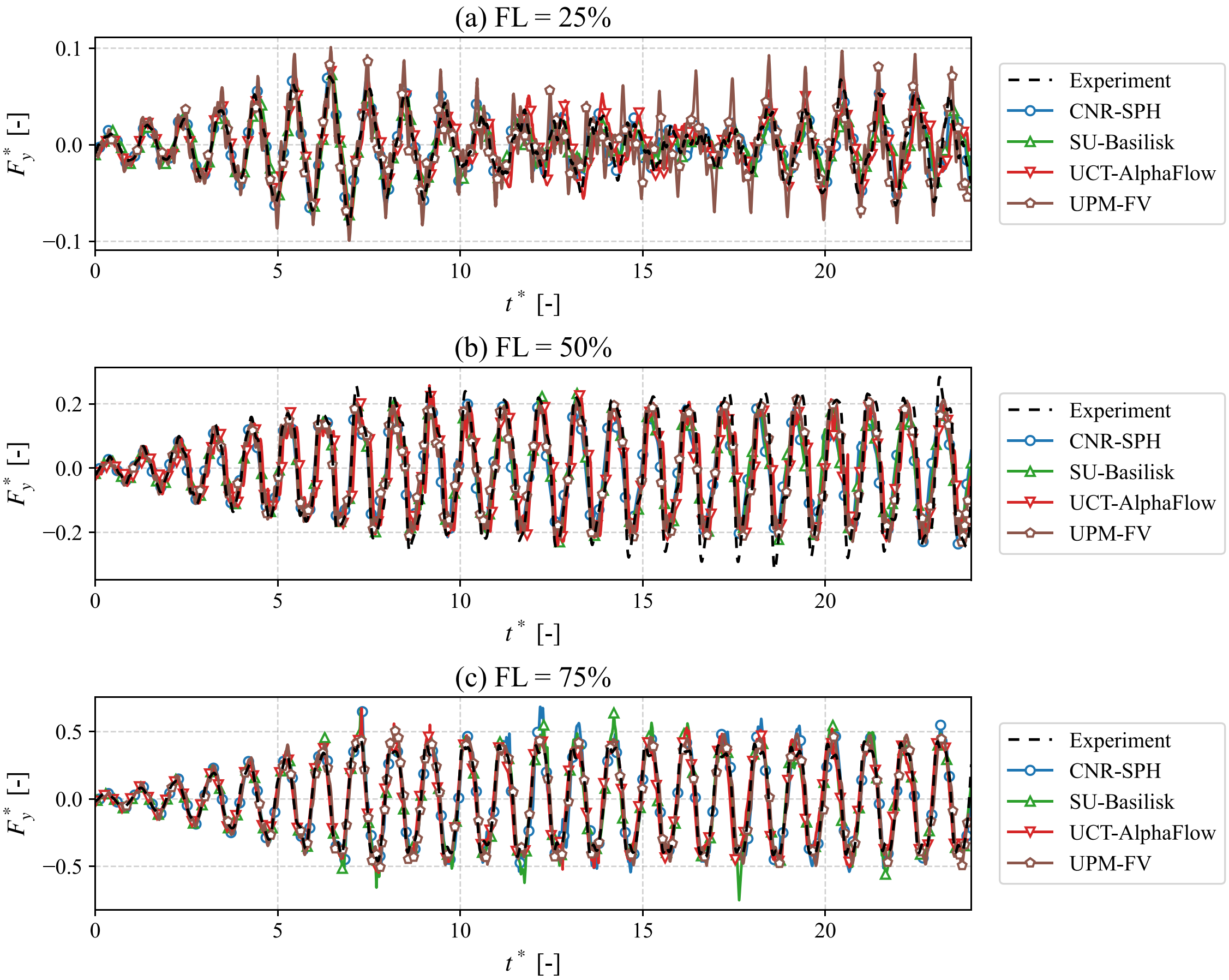

**Fig. 16.** Comparison of the horizontal force for $A = 10$ mm and $f = 2.4$ Hz at different fill levels: (a) FL = 25%, (b) FL = 50%, and (c) FL = 75%.

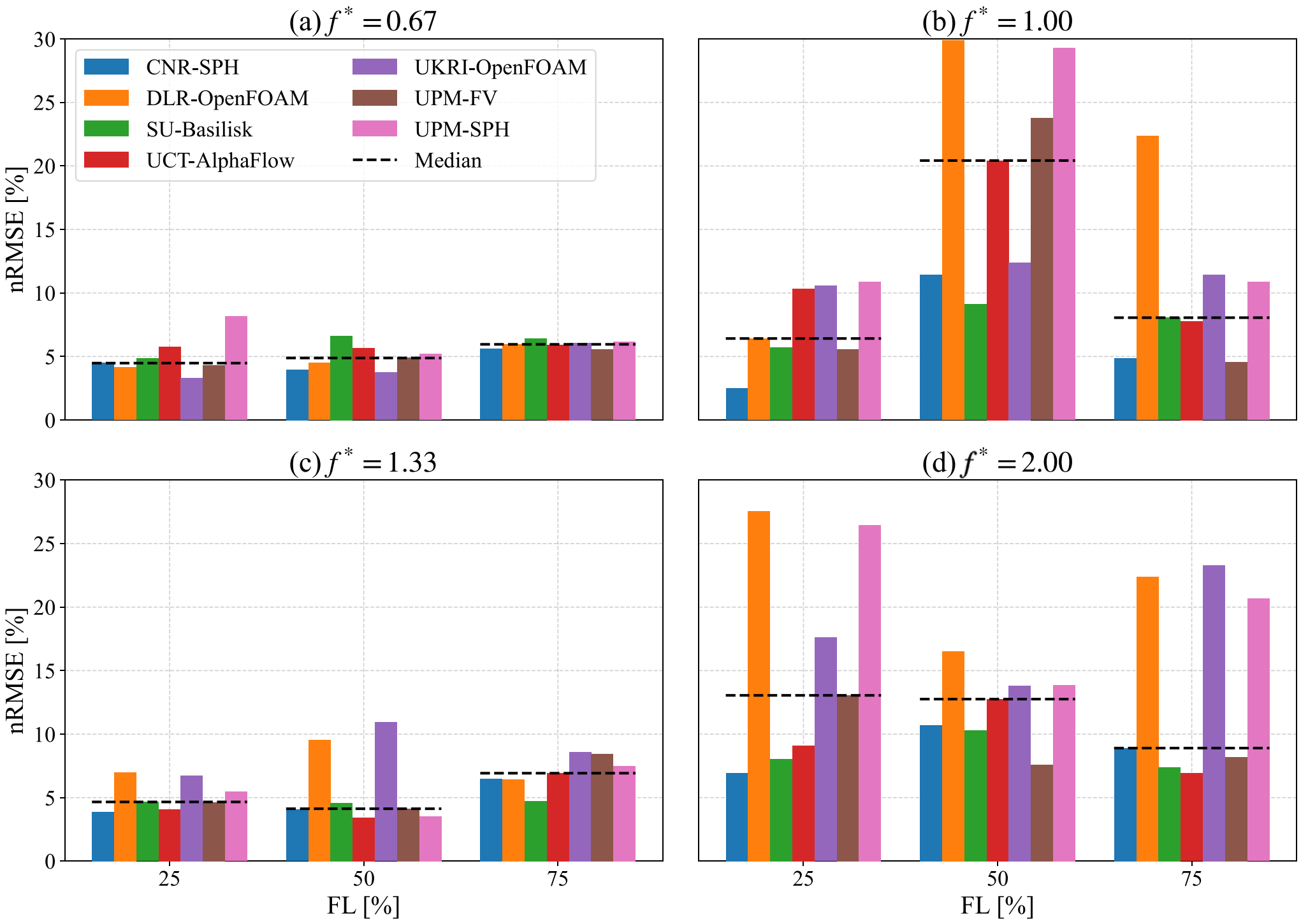

**Fig. 17.** Normalized Root Mean Square Error (nRMSE) of the predicted dimensionless horizontal force ($F_y^*$) relative to the experimental measurements. The accuracy of the numerical solvers is evaluated across varying normalized excitation frequencies ($f^* = f/f_1^{50\%}$) for three volumetric fill levels: FL = 25%, FL = 50%, and FL = 75% (shown as three groups of graphs in each figure). The excitation frequencies are normalized by $f_1^{50\%} = 1.2$ Hz, which is the system's first natural frequency at a 50% fill level. The dotted black line shows the median nRMSE values.

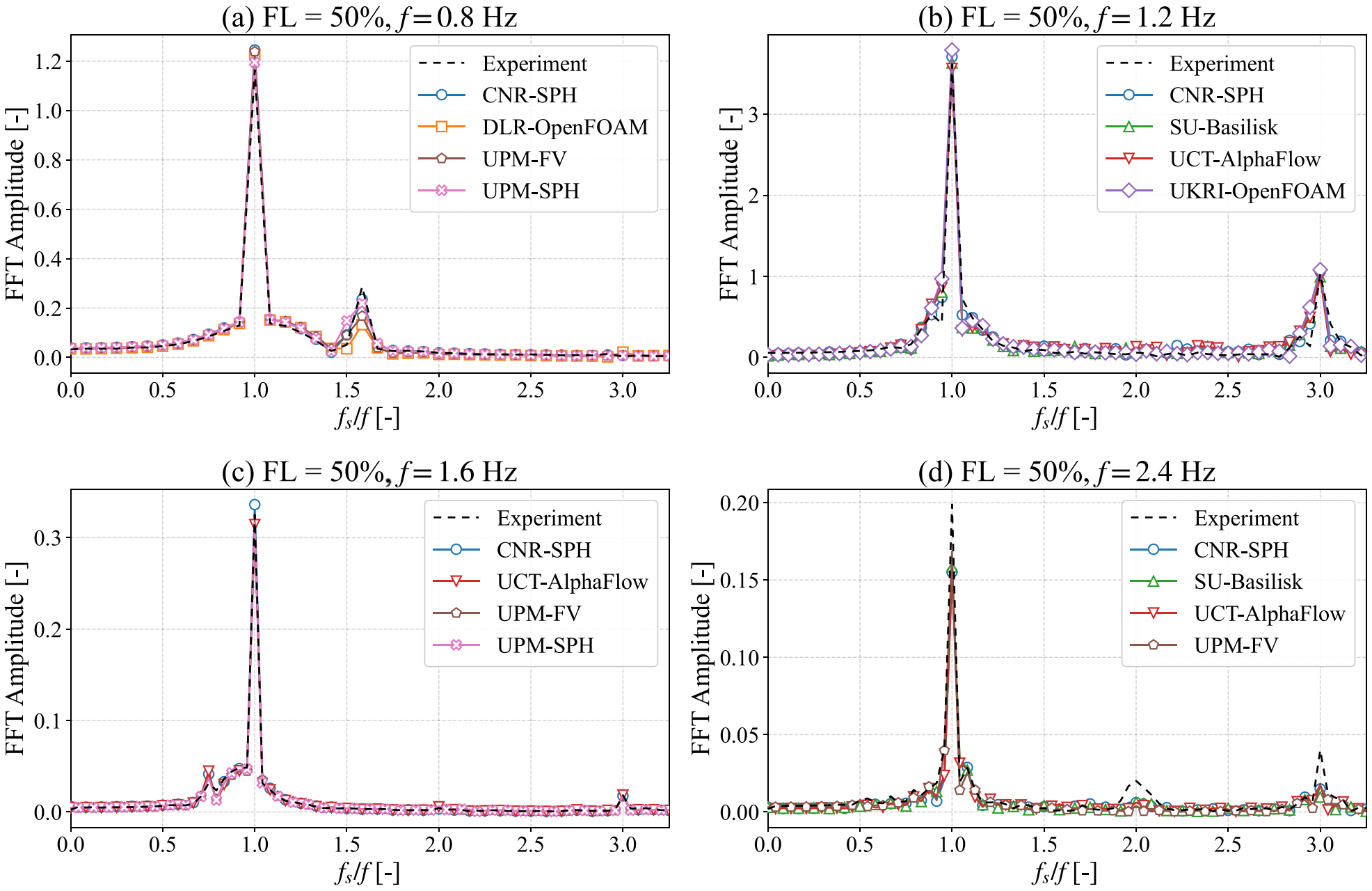

**Fig. 18.** Comparison of the normalized FFT amplitude of the computed and measured horizontal forces, for a 50% fill level (FL = 50%). The spectra are presented for four distinct excitation frequencies: (a) $f = 0.8$ Hz, (b) $f = 1.2$ Hz, (c) $f = 1.6$ Hz, and (d) $f = 2.4$ Hz. The frequency axis is rendered dimensionless by the respective excitation frequency ($f_s/f$) to highlight the dominant harmonic responses.

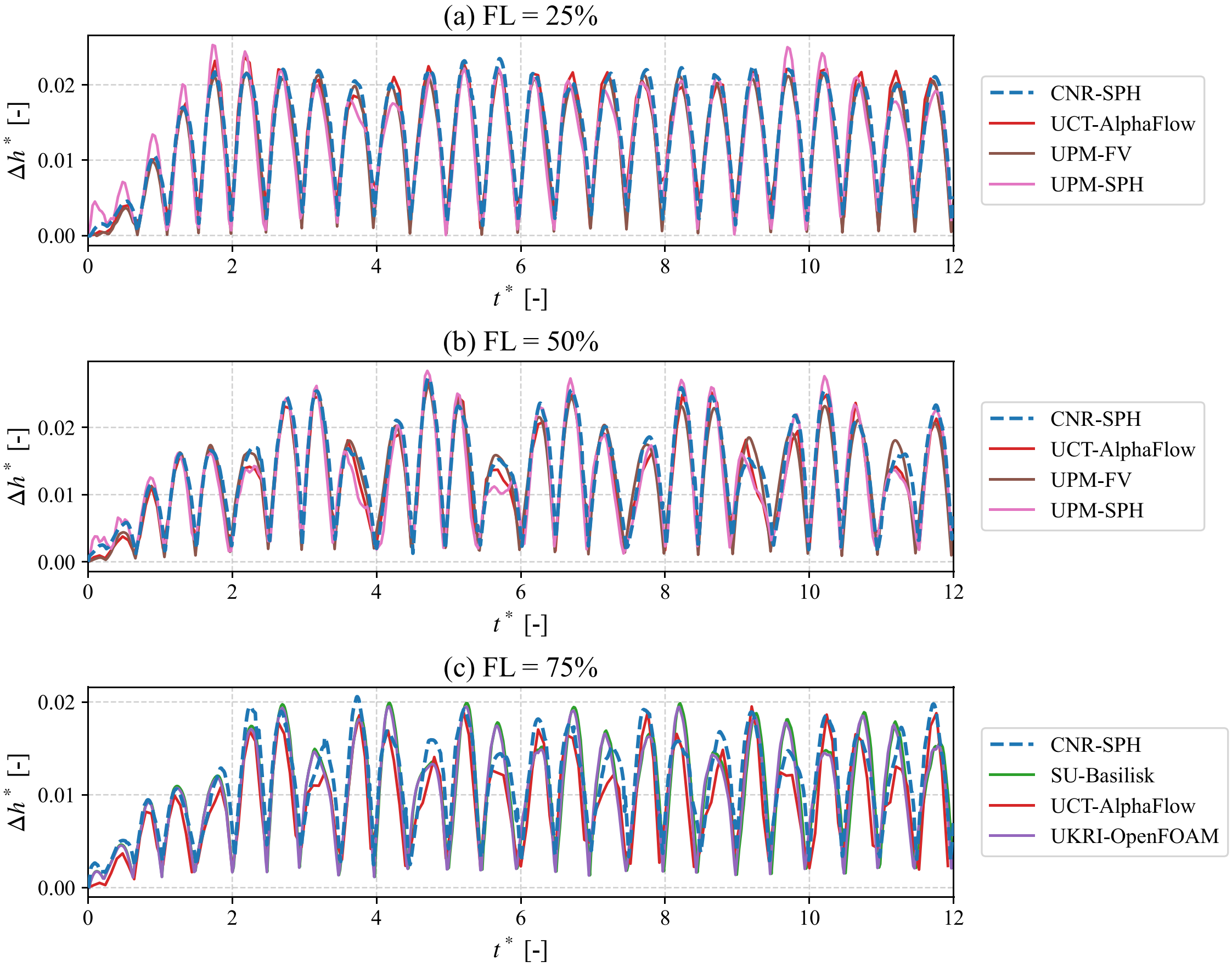

**Fig. 19.** Comparison of the dimensionless maximum free surface elevation ($\Delta h^*$) over dimensionless time ($t/T$) for an oscillation amplitude of $A = 10$ mm and frequency of $f = 0.8$ Hz. The panels present varying volumetric fill levels: (a) Case FS1, FL = 25%; (b) Case FS2, FL = 50%; and (c) Case FS3, FL = 75%.

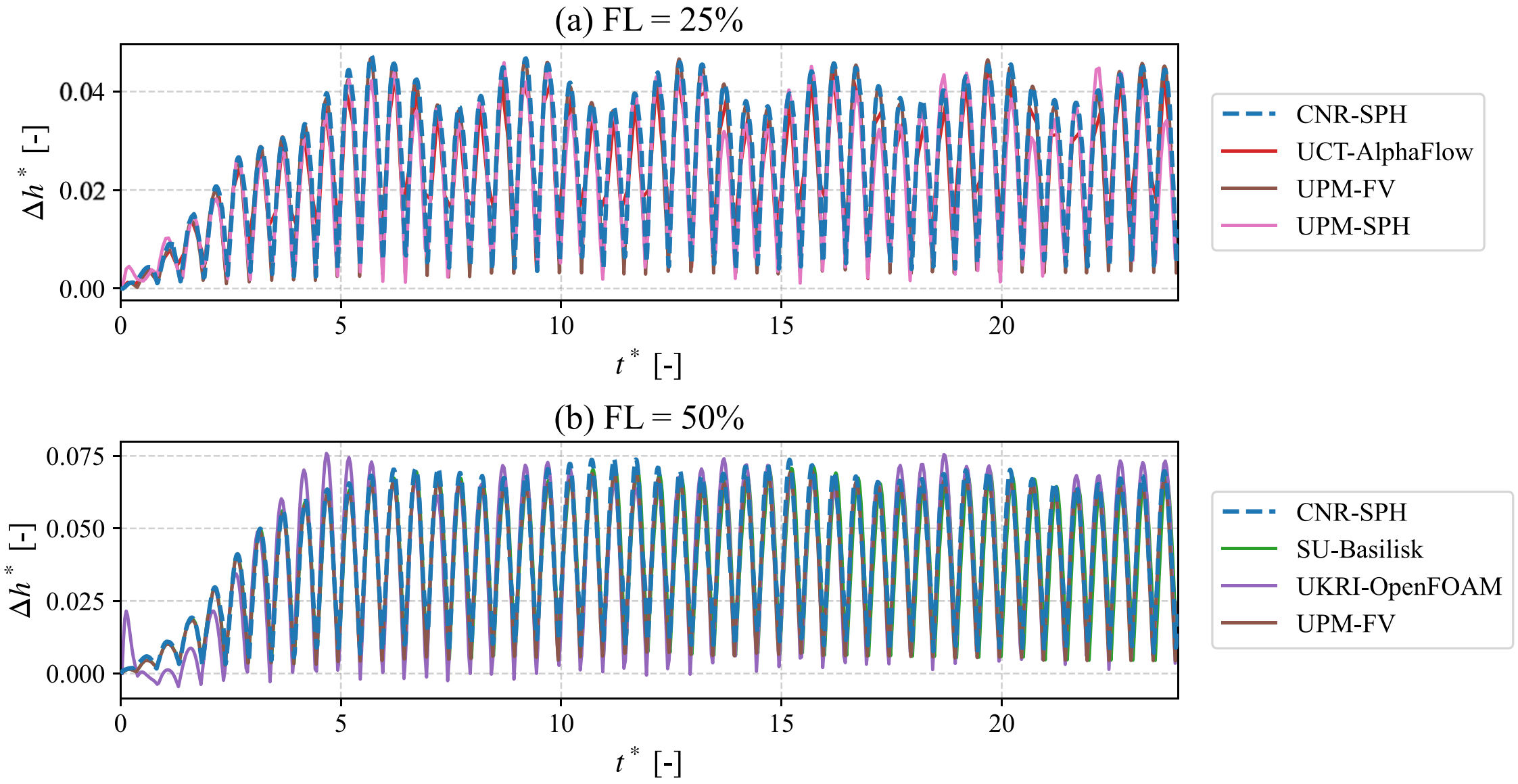

**Fig. 20.** Comparison of the dimensionless maximum free surface elevation ($\Delta h^*$) over dimensionless time ($t/T$) for an oscillation amplitude of $A = 10$ mm and frequency of $f = 1.6$ Hz. The panels present varying volumetric fill levels: (a) Case FS4, $\mathrm{FL} = 25\%$; and (b) Case FS5, $\mathrm{FL} = 50\%$.

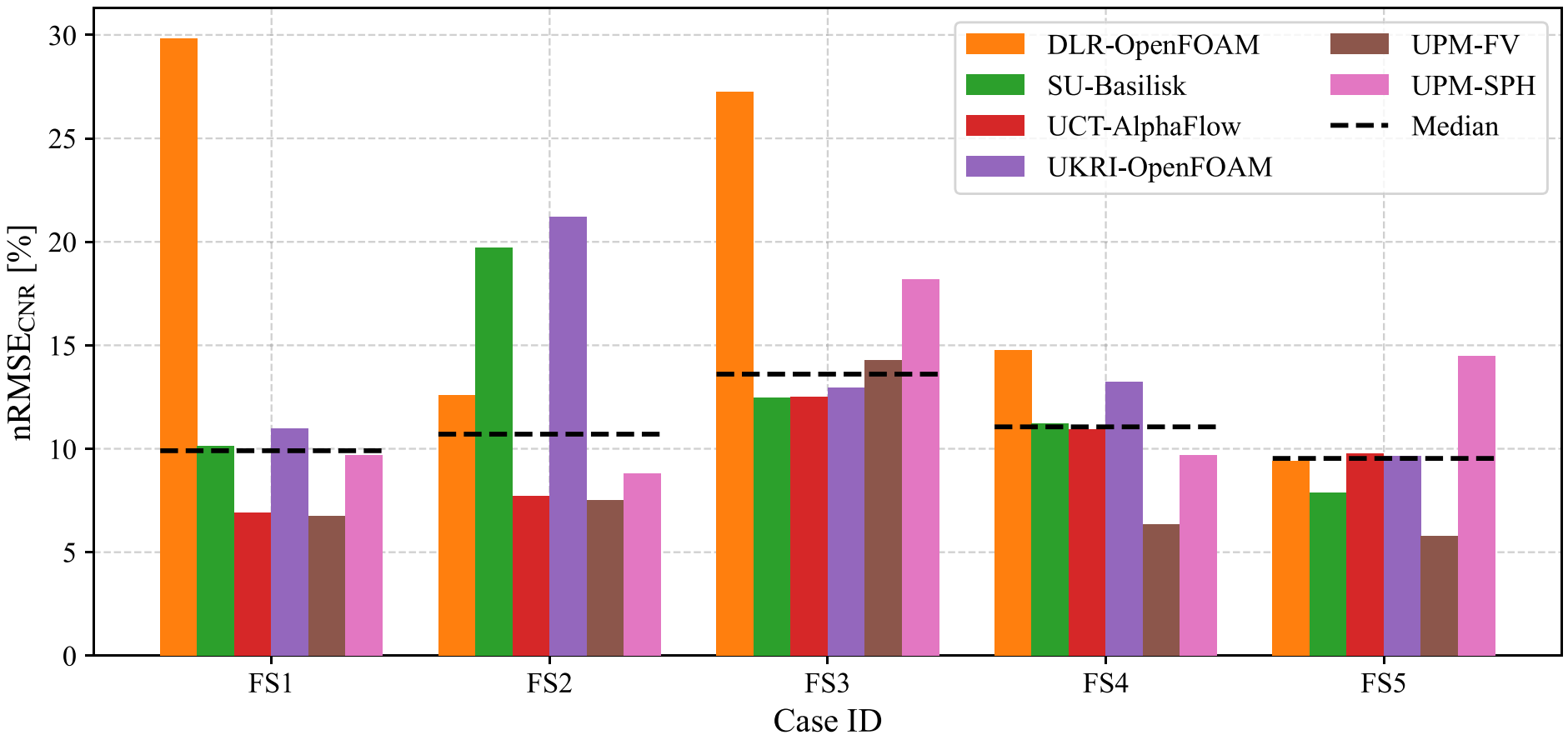

**Fig. 21.** $\mathrm{nRMSE_{CNR}}$ of the dimensionless maximum free surface elevation ($\Delta h^*$). The inter-code variability is evaluated across all five selected cases (FS1–FS5, in Table 11). The dotted black line shows the median value for the participants.

$D$, such that:

$$\mathsf{G}_y^* = \frac{\mathsf{G}_y}{D}. \tag{10}$$

Due to the reasons described in the previous section, the experimental measurements were excluded from the comparison and CNR-SPH results were used as reference instead. Similarly, only the three closest additional results are represented in order to keep the plots with a reduced number of curves.

For the cases FS1, FS2 and FS3 where the excitation frequency is $f = 0.8$ Hz, Fig. 22 presents the centre of mass displacement as a function of time for the three fill levels. We can observe that for all fill levels, the numerical predictions remain very close to each other, with little dispersion among the results. For the cases FS4 and FS5, where the excitation frequency is increased to $f = 1.6$ Hz (see Fig. 23) the numerical predictions closely overlap, consistent with that found for $\Delta h^*$. Fig. 24 shows the $\mathrm{nRMSE_{CNR}}$ of the centre of mass computed values for all participants using the CNR-SPH as reference. In general, a much smaller variability between all numerical models was reached for $G_y$. We can observe that three numerical models consistently measure a $\mathrm{nRMSE_{CNR}}$ below 4%: SU-Basilisk, UCT-AlphaFlow and UPM-FV.

**Table 12**
List of test cases for the snapshots comparisons.

| Case | Amplitude (mm) | Frequency (Hz) | Fill level (%) | Time (s) |
| --- | --- | --- | --- | --- |
| Snap1 | 10 | 1.2 | 25 | 6.26 |
| Snap2 | 10 | 1.6 | 25 | 3.55 |
| Snap3 | 10 | 1.2 | 50 | 6.88 |
| Snap4 | 10 | 2.4 | 50 | 2.70 |
| Snap5 | 10 | 1.2 | 75 | 8.10 |

### *5.4. Qualitative comparison of the free surface snapshots*

We finally do a qualitative comparison between the computed and experimentally recorded free-surface evolution. The cases and time instants chosen are summarized in Table 12. This selection was done so as to include free-surface impacts or runs-up against the tank walls which occur for excitation at the first natural mode (Snap1, Snap3, Snap5), a case showing the behaviour far from resonance (Snap2), and a case where the second natural mode is excited (Snap4).

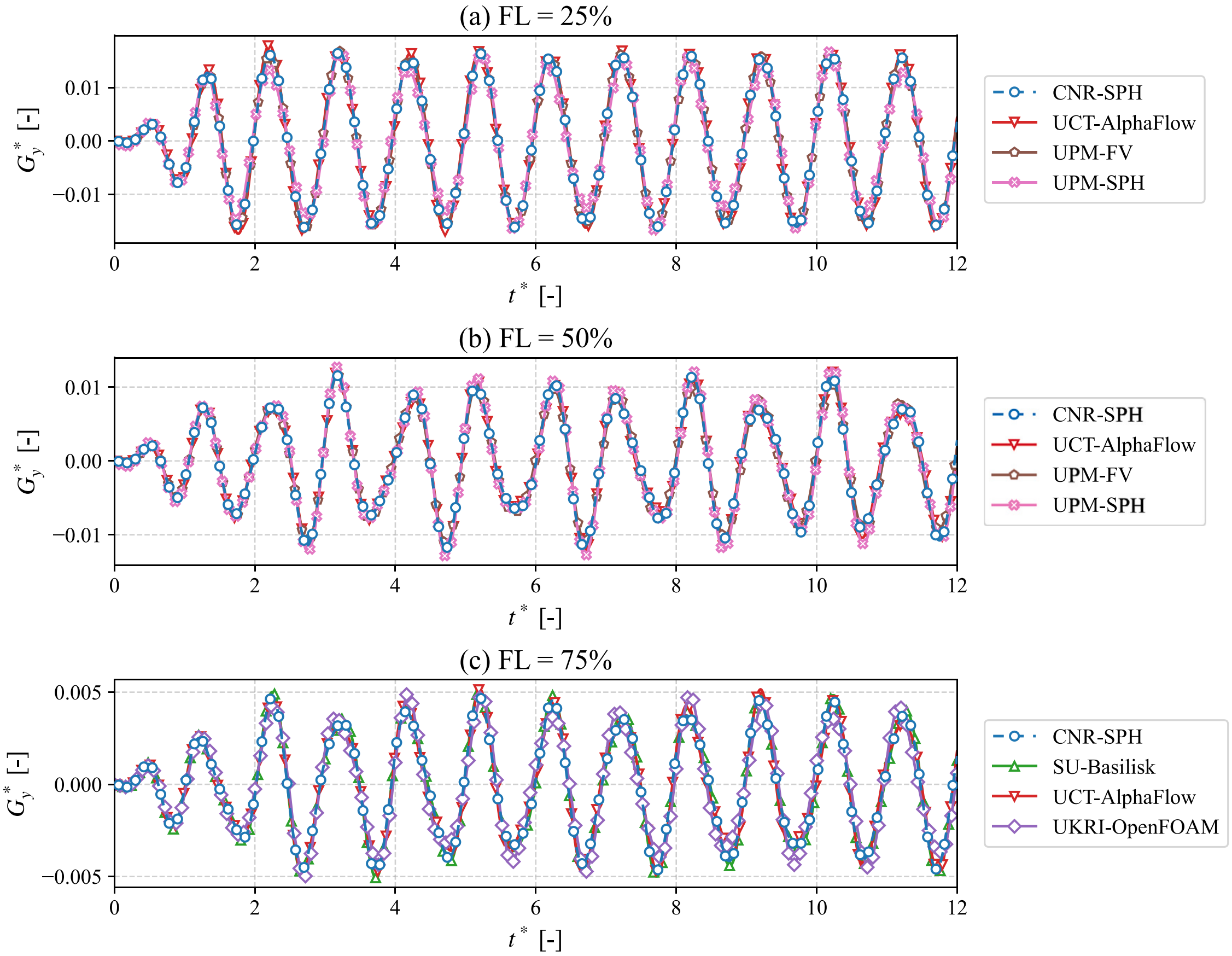

**Fig. 22.** Comparison of the dimensionless horizontal position of the liquid centre of mass ($G_y^*$) over dimensionless time ($t/T$) for an oscillation amplitude of $A = 10$ mm and frequency of $f = 0.8$ Hz. The panels present varying volumetric fill levels: (a) Case FS1, $\text{FL} = 25\%$; (b) Case FS2, $\text{FL} = 50\%$; and (c) Case FS3, $\text{FL} = 75\%$.

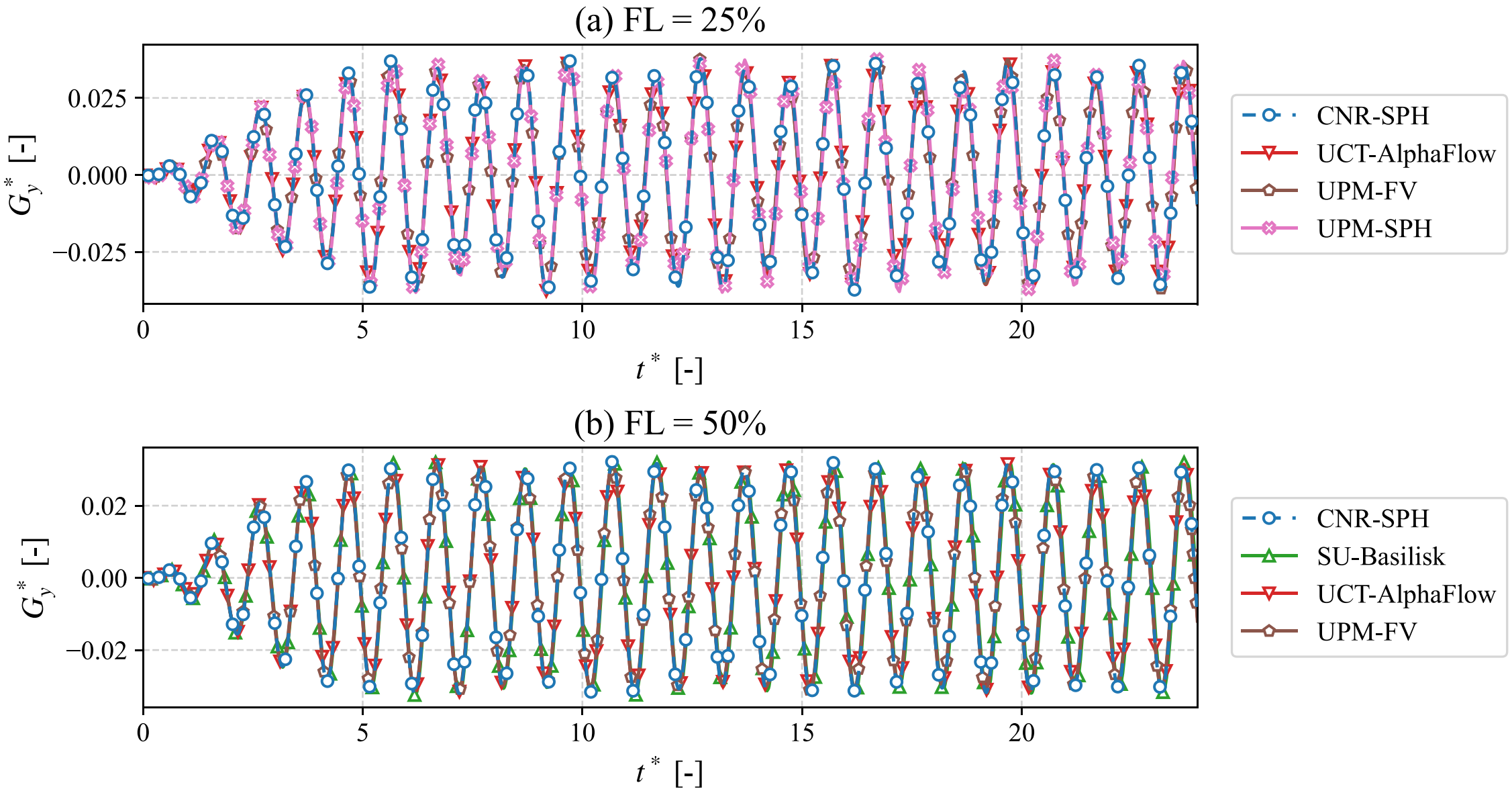

**Fig. 23.** Comparison of the dimensionless horizontal position of the liquid centre of mass ($G_y^*$) over dimensionless time ($t/T$) for an oscillation amplitude of $A = 10$ mm and frequency of $f = 1.6$ Hz. The panels present varying volumetric fill levels: (a) Case FS4, $\text{FL} = 25\%$; and (b) Case FS5, $\text{FL} = 50\%$.

Figs. 25 and 26 depict the interface at $t = 6.28$ s (Snap1) and $t = 6.88$ s (Snap3) seconds for 25% and 50% fill levels, respectively, and frequency close to the first natural frequency $f = 1.2$ Hz for both cases. We can appreciate the impact between the flow and the circular walls of the tank and the consequent run-up and splashing. The numerical predictions shows that liquid domain is consistently more compact compared to the experimental snapshot. However, overall all numerical models are able to consistently predict the bulk of the liquid interface accurately. The UPM-SPH result shows a thicker free surface due to the fact that the computation is 3D. The other code that uses a full 3D geometry is the UPM-FV, but a plane cut normal to the tank axis was used to compute the free surface.

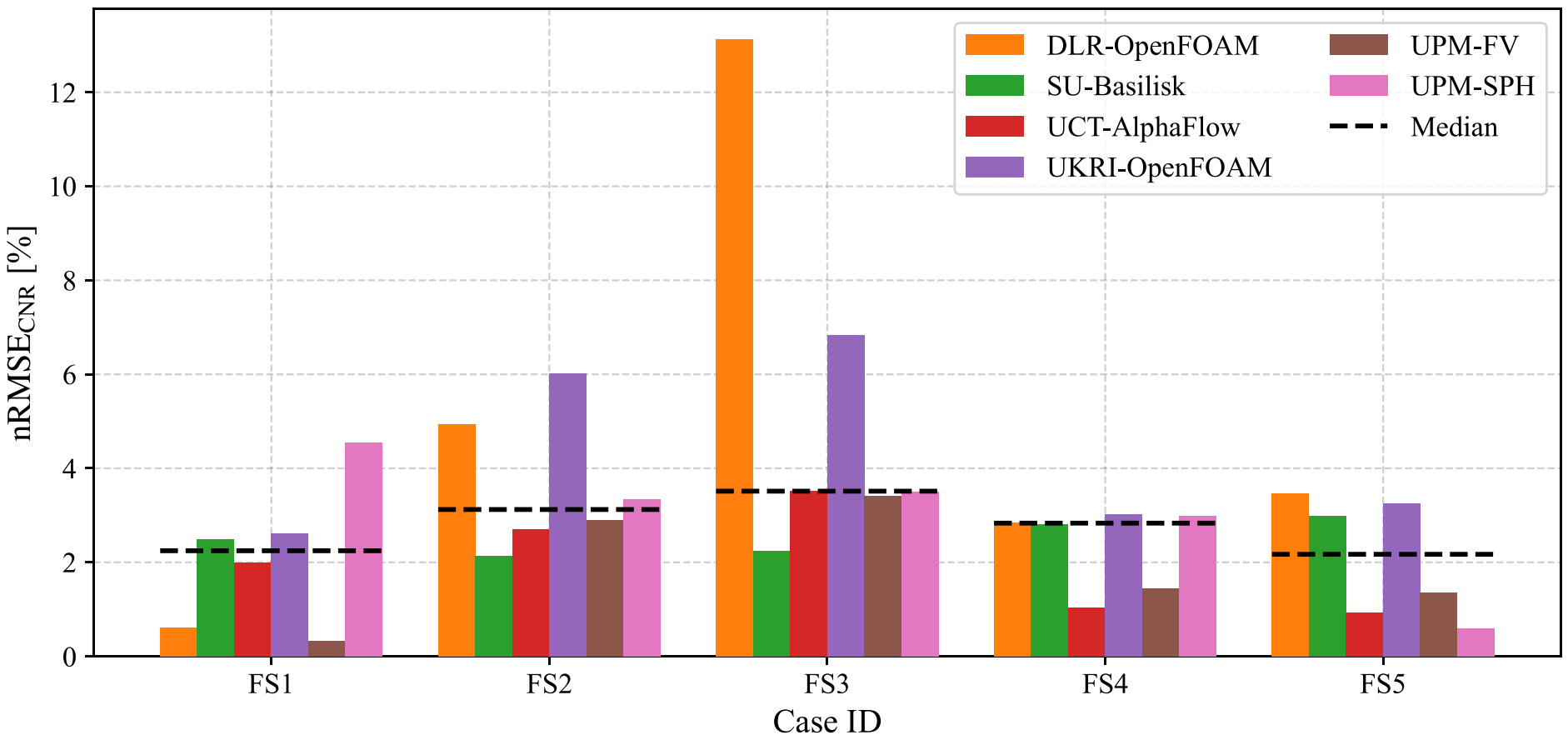

**Fig. 24.** $\text{nRMSE}_{\text{CNR}}$ of the predicted dimensionless horizontal position of the centre of mass ($G_y^*$). The inter-code variability is evaluated across all five selected cases (FS1–FS5, in Table 11). The dotted black line shows the median value for the participants.

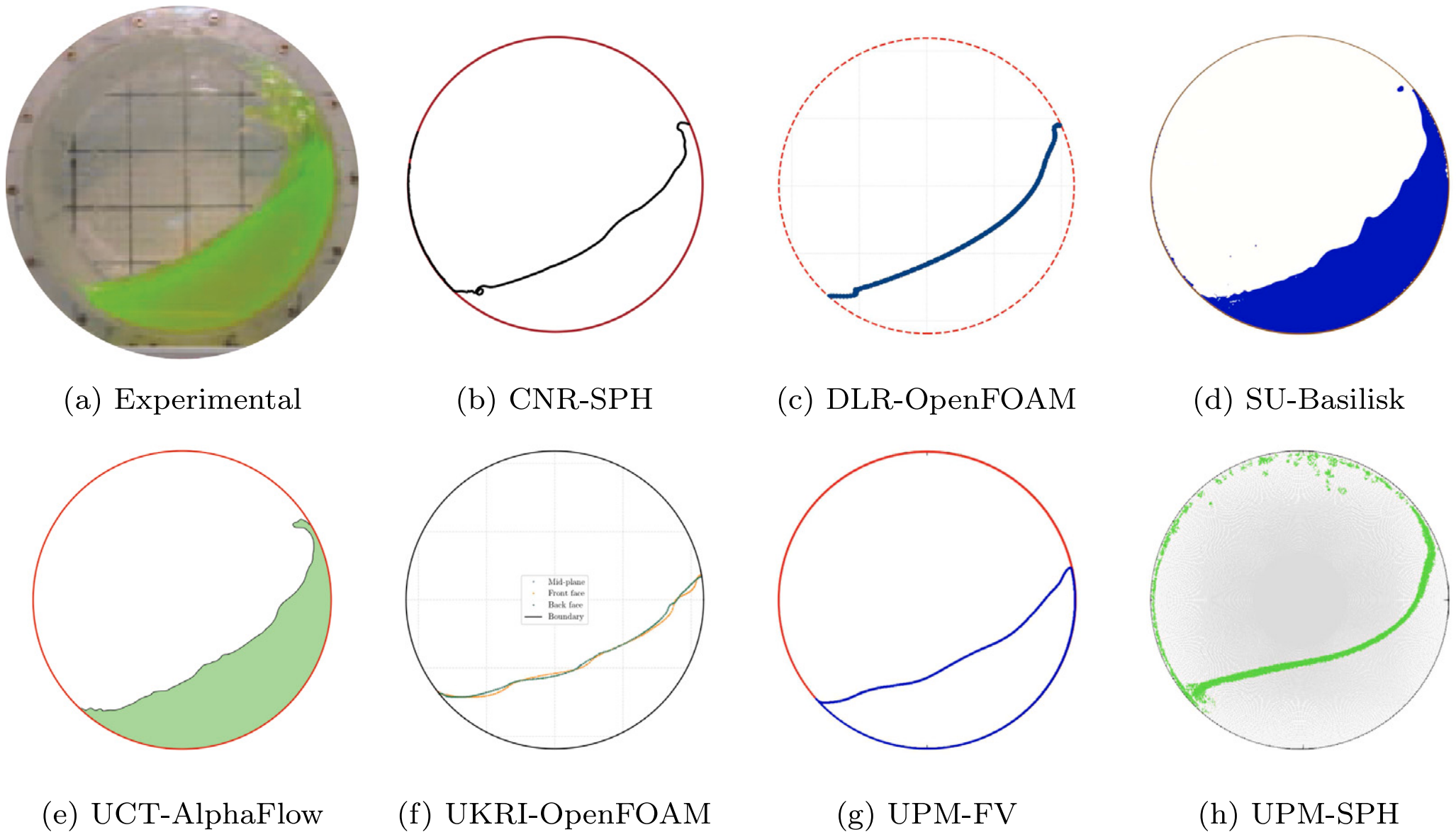

**Fig. 25.** Interface profiles comparison: FL = 25%, A = 10 mm, $f = 1.2$ Hz, at $t = 6.28$ s.

Figs. 27 and 28 compare the experimental snapshots at $t = 8.10$ s (Snap5) and $t = 3.55$ s (Snap2) seconds for 75% and $f = 1.2$ Hz and 25% and $f = 1.6$ Hz fill levels respectively. As the free surface remains quite compact in both cases the numerical predictions show a good agreement with the experimental counterpart.

Fig. 29 compares the experimental snapshots at $t = 2.70$ s (Snap4) for 50% fill and $f = 2.4$ Hz, which correspond to a typical excitation close to the second natural sloshing mode. All numerical predictions show the two elevated interface levels and in the correct locations, while the majority agree on the elevation magnitude.

## 6. Conclusions

The objective of this article was to evaluate the accuracy of a range of computational fluid dynamics tools to model a partially filled cylindrical tank under harmonic lateral excitation. The assessment considered fill levels of 25%, 50%, and 75%, and excitation frequencies of 0.8, 1.2, 1.6, and 2.4 Hz. Of these, 1.2 Hz and 2.4 Hz coincide with the first and second natural frequencies, respectively.

The first quantitative validation focussed on determining the accuracy with which the measured hydrodynamic lateral force could be computed. For the lowest excitation frequency, $f = 0.8$ Hz, the free surface deformation remains small and the force follows the excitation frequency. Under these conditions, the typical modelling normalized root-mean-square (nRMSE) error was around 5%. At $f = 1.2$ Hz and 50% fill, close to the first natural frequency, violent slosh appears. The non-dimensional force increased by a factor of 5 compared with the 0.8 Hz cases, and the signals show the “churchroof” shape. For this case the best performing code achieved an nRMSE of 10%.

For the intermediate excitation frequency, $f = 1.6$ Hz, combined with 25% and 50% fill levels, the models again showed good agreement with the experiments. At 75% fill, the experimental response becomes more complex, so fewer codes remain close to the experimental force peaks. For $f = 2.4$ Hz, close to the second natural frequency, results show that most of the numerical models are still able to reproduce the experiments with reasonable precision. An FFT analysis showed that the dominant peak is at the excitation frequency, while the additional peaks associated to the first natural frequency (beating phenomenon) were well captured by all numerical models.

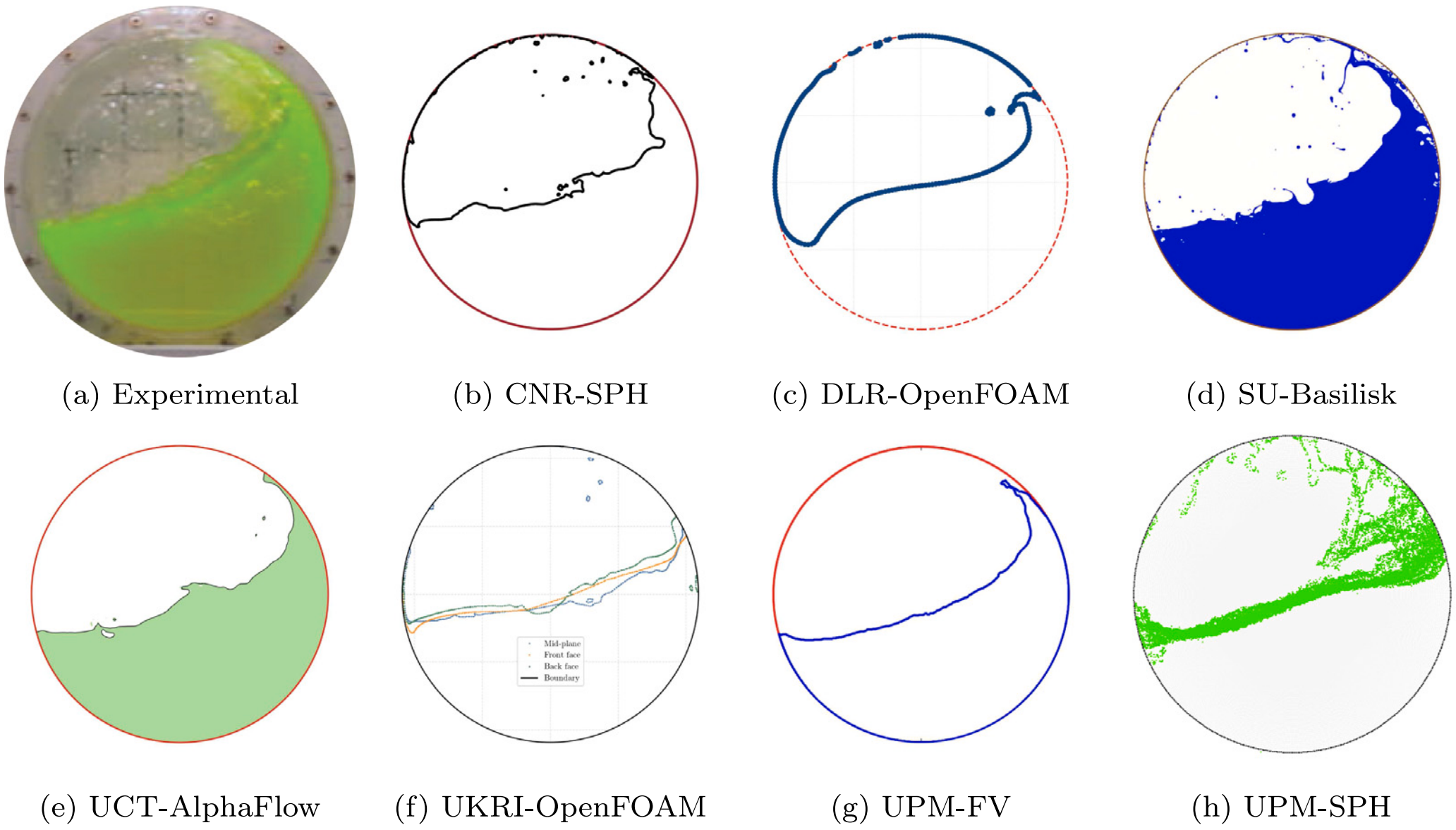

**Fig. 26.** Interface profiles comparison: FL = 50%, A = 10 mm, $f = 1.2$ Hz, at $t = 6.88$ s.

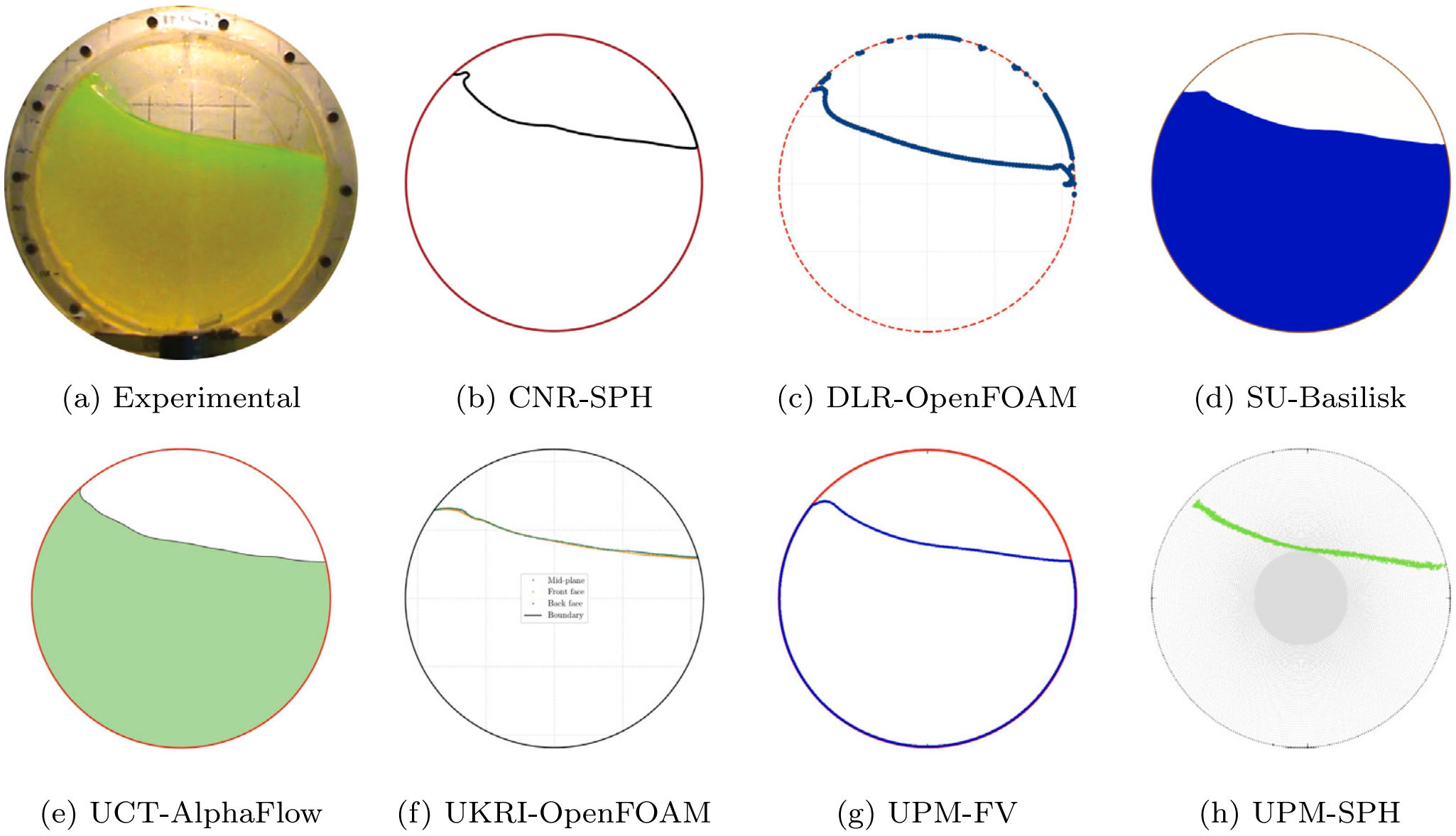

**Fig. 27.** Interface profiles comparison: FL = 75%, A = 10 mm, $f = 1.2$ Hz, at $t = 8.10$ s.

The comparison of free-surface elevation and liquid centre-of-mass displacement provided complementary information. Using the CNR-SPH results as reference, the median $\mathrm{nRMSE_{CNR}}$ for the other numerical results remained between 10%–15%. The horizontal displacement of the liquid centre of mass showed inter-code variability with three codes achieving an $\mathrm{nRMSE_{CNR}}$ below 4%. Note that the free-surface elevation and centre-of-mass comparison measured scatter between codes rather than agreement with measurement.

The direct comparison of free-surface snapshots reached findings similar to above. During wall impacts and splashing close to the first natural frequency, the numerical predictions differed from measurements by keeping the liquid domain more compact than the experimental images. When the free-surface remained intact, the numerical predictions showed good agreement with the experiments. For the 50% fill case at $f = 2.4$ Hz, the methods accurately captured the shape of the free surface with only some minor variations on the two maximum water levels associated with the second natural mode.

In conclusion, all numerical approaches used are able to provide a reasonable approximation of the dominant sloshing regimes for the slosh cases considered. Differences between numerical models were most pronounced for more violent resonant cases where the median nRMSE values can reach up to 20% with individual numerical model nRMSE ranging from 10% up to 30% for FL = 50% and $f = 1.2$ Hz. These resonant, breaking-wave conditions remain the most demanding to model, and are where further model development should focus. Finally, the two three-dimensional submissions did not systematically outperform the two-dimensional models across the cases considered, consistent with the largely two-dimensional character of the flow.

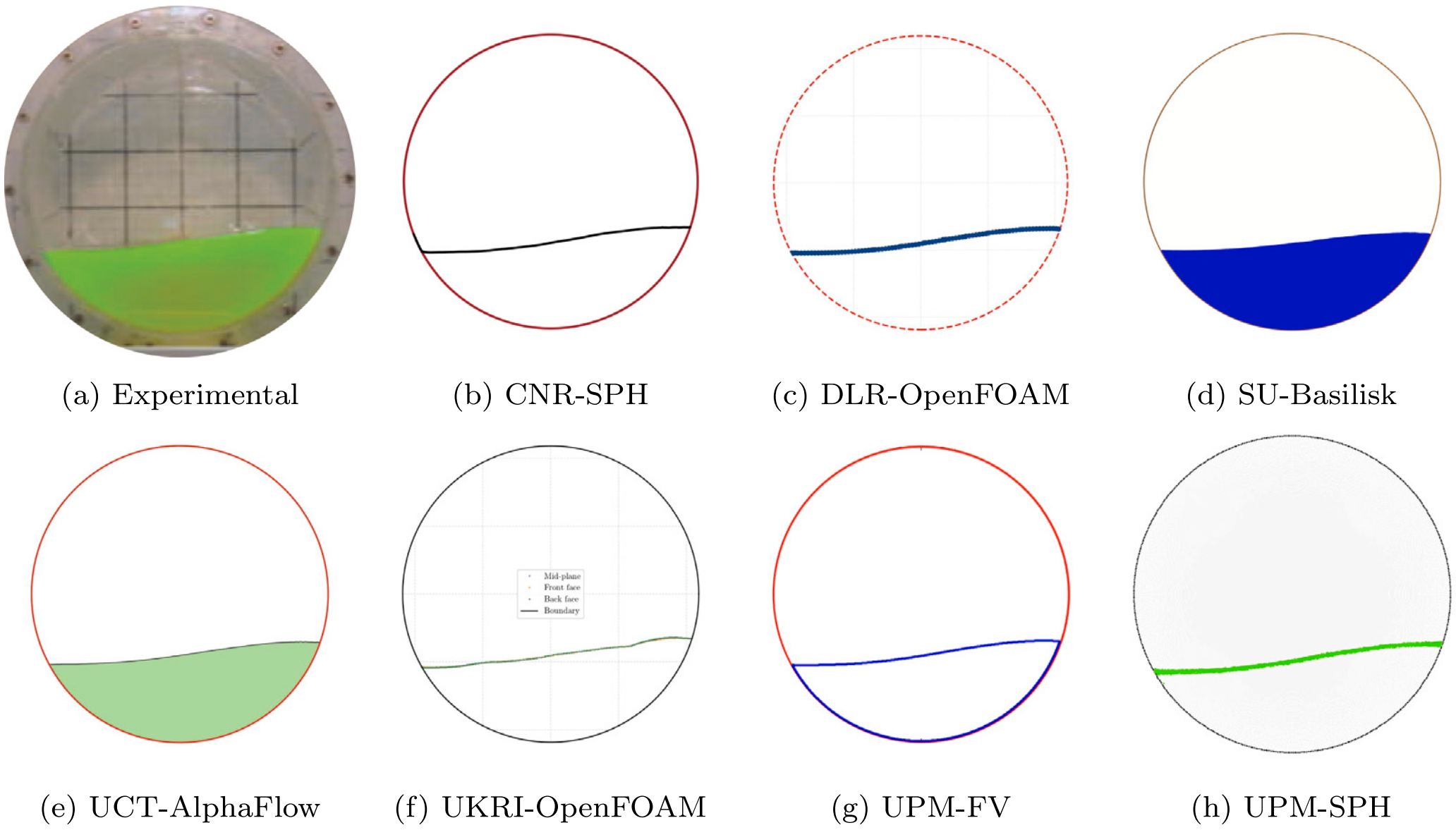

**Fig. 28.** Interface profiles comparison: FL = 25%, A = 10 mm, $f$ = 1.6 Hz, at $t = 3.55$ s.

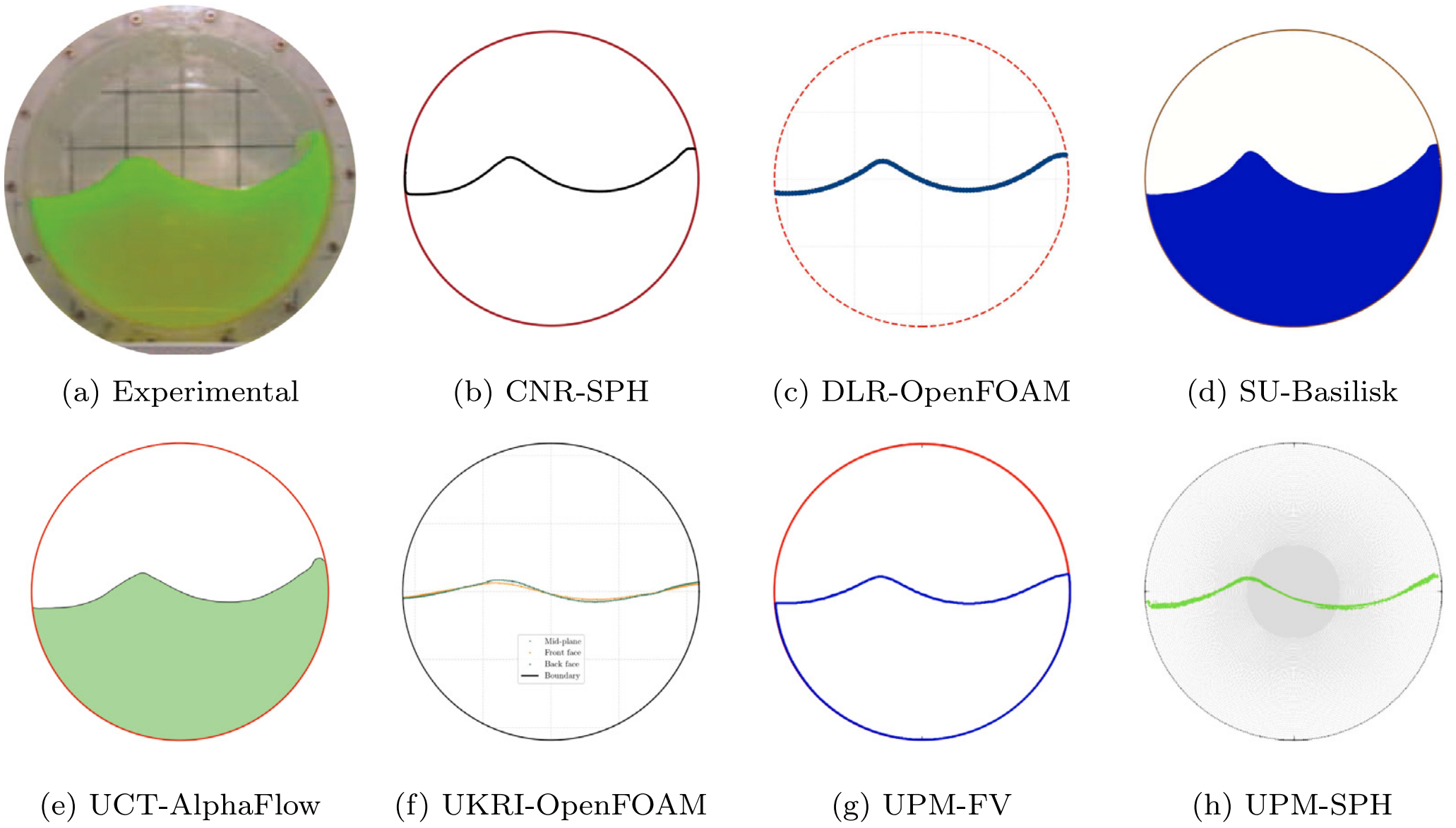

**Fig. 29.** Interface profiles comparison: FL = 50%, A = 10 mm, $f$ = 2.4 Hz, at $t = 2.70$ s.

## CRediT authorship contribution statement

**Pavan Kumar Kirar:** Writing – review & editing, Writing – original draft, Visualization, Validation, Software, Methodology, Investigation, Formal analysis, Data curation. **Gioele Ruffini:** Writing – review & editing, Writing – original draft, Visualization, Validation, Software, Methodology, Investigation, Formal analysis, Data curation. **Ignacio Sánchez-Ojeda:** Writing – original draft, Visualization, Validation, Software, Methodology, Investigation, Formal analysis. **Maxwell Bischof:** Writing – original draft, Visualization, Validation, Methodology, Investigation, Formal analysis, Data curation. **Mohamad Amin Ghazi:** Writing – original draft, Visualization, Validation, Software, Methodology, Investigation, Formal analysis. **Leo Gonzalez:** Writing – review & editing, Writing – original draft, Software, Project administration, Methodology, Investigation, Funding acquisition, Conceptualization. **Cristian Flores:** Writing – original draft, Visualization, Validation, Software. **Adrian Krieger:** Writing – original draft, Visualization, Validation, Software, Methodology, Investigation, Formal analysis. **Omar Ahmed Mahfoze:** Writing – original draft, Visualization, Validation, Software, Methodology, Investigation, Funding acquisition, Formal analysis. **Wendi Liu:** Writing – review & editing, Resources,

Investigation, Funding acquisition. **Arnaud G. Malan:** Writing – review & editing, Supervision, Software, Resources, Methodology, Investigation, Funding acquisition, Formal analysis. **Jacob Maarek:** Writing – review & editing, Visualization, Validation, Software, Methodology, Investigation, Formal analysis. **Edoardo Cipriano:** Writing – review & editing, Writing – original draft. **Stéphane Zaleski:** Writing – review & editing, Supervision, Software, Resources, Methodology, Investigation, Funding acquisition, Formal analysis, Conceptualization.

## Declaration of competing interest

The authors declare the following financial interests/personal relationships which may be considered as potential competing interests: Given prof. Stéphane Zaleski role as Editor, had no involvement in the peer review of this article and had no access to information regarding its peer review. Full responsibility for the editorial process for this article was delegated to another journal editor. If there are other authors, they declare that they have no known competing financial interests or personal relationships that could have appeared to influence the work reported in this paper.

## Acknowledgements

The authors acknowledge the European Union for supporting this research with funding from the project Hydrogen Aircraft Sloshing Tank Advancements (HASTA, 101138003) project. M. Bischof and A. Malan also received co-funding from the National Research Foundation of South Africa (Grant no. 89916).[1] W. Liu and O. A. Mahfoze also received funding from the Engineering and Physical Sciences Research Council (EPSRC) project “High End Computing Consortium for Wave Structure Interaction (HEC-WSI)” EP/X035751/1. Cristian Flores, Mohamad Amin Ghazi and Ignacio Sánchez-Ojeda gratefully acknowledge the CeSViMa at the Universidad Politécnica de Madrid https://www.cesvima.upm.es/ for providing computing resources on Magerit Supercomputer. The SU group acknowledges receipt of support from the GENCI supercomputing federation, through grants on the TGCC Irene Rome machine.

## Appendix A. Hydrodynamic forces

As the CFD results just take into account the hydrodynamic forces, to compare experimental results to computer simulations it is necessary to remove the parts of the force and torque of the *wet test* that correspond to the *dry test*.

Using the subindex $LC$ for the load cell measurements and $F$ for the fluid action, we can apply Newton’s law to describe the dynamics of the tank when contains sloshing fluid:

$$\mathbf{F}_{LC} + \mathbf{F}_F + m\mathbf{g} = m\mathbf{a} \tag{A.1}$$

where $\mathbf{F}_{LC}$ is the force measured by the load cell, $\mathbf{F}_F$ is the force produced by the fluid confined in the tank, $m$ is the mass of the solid objects that are accelerated during the forced movement, this is the solid methacrylate tank, the aluminium plate and the load cell itself and $\mathbf{g}$ is gravity. Let us particularize this equation to the dry case (superscript $d$):

$$\mathbf{F}_{LC}^d + m\mathbf{g} = m\mathbf{a}^d \tag{A.2}$$

as in the dry case $F_F^d = 0$. In the wet case (superscript $f$), the tank contains certain fill level of fluid, consequently Eq. (A.1) can be written as:

$$\mathbf{F}_{LC}^f + \mathbf{F}_F^f + m\mathbf{g} = m\mathbf{a}^f \tag{A.3}$$

[1] The opinions, findings and conclusions or recommendations expressed are that of the author alone, and the NRF accepts no liability whatsoever in this regard.

**Table B.13**
Time synchronization applied to the filled cases forces time series.

| Case ID | $\mathrm{d}t_{(dry-filled)}$ (s) |
| --- | --- |
| 25_10_08 | 0 |
| 25_10_12 | −0.025 |
| 25_10_16 | 0 |
| 25_10_24 | −0.0065 |
| 50_10_08 | 0 |
| 50_10_12 | −0.03 |
| 50_10_16 | −0.025 |
| 50_10_24 | 0 |
| 75_10_08 | 0.025 |
| 75_10_12 | −0.0065 |
| 75_10_16 | 0.015 |
| 75_10_24 | 0.01 |

Subtracting the Eqs. (A.3) from Eq. (A.2)

$$\mathbf{F}_{LC}^f - \mathbf{F}_{LC}^d + \mathbf{F}_F^f = m(\mathbf{a}^f - \mathbf{a}^d) \tag{A.4}$$

where the force due to the fluid action $\mathbf{F}_F^f$ that could be compared to the CFD results is:

$$\mathbf{F}_F^f = \mathbf{F}_{LC}^d - \mathbf{F}_{LC}^f + m(\mathbf{a}^f - \mathbf{a}^d) \tag{A.5}$$

as our experimental tests the accelerations of the tank measured in the dry and wet case are very similar $\mathbf{a}^f \approx \mathbf{a}^d$, the fluid force can be approximated as the difference between the load cell measurement in the dry and wet cases.

$$\mathbf{F}_F^f = \mathbf{F}_{LC}^d - \mathbf{F}_{LC}^f \tag{A.6}$$

As the final result for comparison with the CFD data is defined as the difference between the forces measured in the filled tank ($F_{LC}^f$) and the dry tank ($F_{LC}^d$), as shown in Eq. (A.6), precise signal synchronization is required to minimize experimental error. The procedure used to achieve this synchronization from the measured curves is detailed in Appendix A.

## Appendix B. Forces synchronization

As explained in the previous sections, Eq. (A.6) can be used to calculate the hydrodynamic forces $F_F^f$ starting from the filtered total $F_{LC}^f$ and dry ones $F_{LC}^d$ (filtered with a low pass filter at 25 Hz). Should be noted that, perfect synchronization of the signals should be achieved especially for cases where resulting hydrodynamic force is much smaller than the one due to the dry mass of the tank. To ensure that this is the case the displacement time series of the dry and filled cases are compared to identify possible time synchronization errors due to the experimental apparatus. Fig. B.30a shows and example for the 50% filling with $f = 1.2$ Hz where dry and filled cases displacements signals are compared. It is clear that the two signals are not synchronized in this case resulting in negative effects in the calculation of the $F_F^f$. To avoid errors, the results for the filled case are then synchronized (see Fig. B.30 b) using only the displacements time series; this allows to rule out any possible physical phase shift present in the forces signals. The same $dt$ values found for the displacement are also applied to the filled cases forces signals before calculating the final hydrodynamic force.

This procedure was carried out for every case present in this study the values to allow the filled cases to be synchronized with the dry ones are reported in Table B.13.

## Data availability

Data will be made available on request.

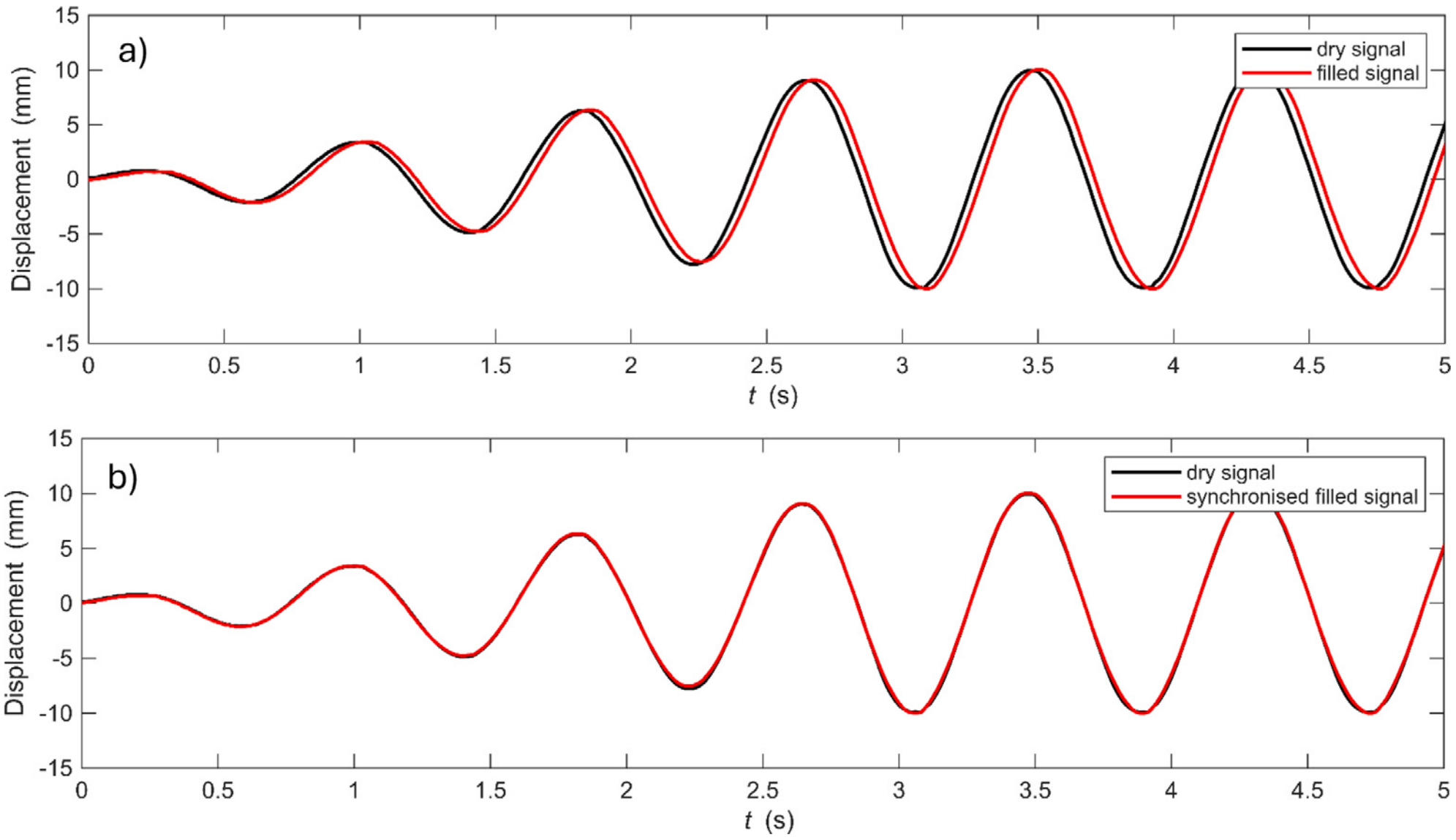

**Fig. B.30.** Example of (a) synchronization error of measurements between dry and filled cases for the 50% filling with $f = 1.2$ Hz and (b) final synchronized signals.